\documentclass[prd,nofootinbib,12pt]{revtex4}

\usepackage{lineno}
\usepackage{amsfonts,amssymb,amsmath,mathrsfs}
\usepackage{graphicx,epsfig,xcolor,appendix}
\usepackage{hyperref}

\begin{document}

\title{Krylov Complexity beyond Particle Number: Quantum Geometry and Entanglement in Non-Inertial Systems}

\author{Lei-Hua Liu$^{1}$}
\email[Corresponding author: ]{liuleihua8899@hotmail.com }
\affiliation{$^1$Department of Physics, College of Physics, Mechanical and Electrical Engineering, Jishou University, Jishou 416000, China}
\author{Tao Li$^{2}$}\email{2022700450@stu.jsu.edu.cn}
\affiliation{$^2$Department of Physics, Guizhou Minzu University, Guiyang 550025, China}

\begin{abstract}

We examine whether the reduced state of the right modes fixes the global Krylov complexity of Bogoliubov pairs. Starting from the vacuum with a time-independent Hamiltonian, a single bosonic or fermionic pair has complexity $C_K$ equal to its mean occupation, and its Fubini--Study area over one phase period is $\pi C_K$. Next, we take two independent pairs with equal couplings and compare detunings $(u,u)$ and $(u,-u)$. Both yield the same right-mode density matrix at all times, yet flipping the sign of one detuning can raise the global complexity by at least $(1-\mathcal F_\sigma)/2$, where $\mathcal F_\sigma$ is the squared overlap between the single-pair states with opposite detunings. This lower bound holds for both bosons and fermions. At zero detuning, our model recovers the Unruh spectrum, while nonzero detuning lowers the occupation at every positive frequency under the same calibration. Finally, for $m$ identical bosonic channels with fixed total mean $\Lambda>0$, the pair number approaches a Poisson distribution and the collective geometry flattens; $C_K$ stays equal to $\Lambda$, whereas the right--left entanglement entropy grows as $\Lambda\ln m$.
\end{abstract}

\maketitle

\section{Introduction}
\label{introduction}

A uniformly accelerated observer sees a thermal spectrum in the Minkowski vacuum \cite{Fulling:1972md,Davies:1974th,Unruh:1976db,Crispino:2007eb}. In the Rindler basis, this vacuum consists of correlated right--left mode pairs \cite{Peres:2002wx,Fuentes-Schuller:2004iaz,Bruschi:2010mc}, and tracing out the left modes drops the relative phases between different pair occupations. This leads to a simple question: can two evolutions produce the same right-mode density matrix at all times yet have different global Krylov complexities? To test this, we use spread complexity, defined as the mean index in the Lanczos basis generated by the Hamiltonian and the initial state \cite{Nandy:2024evd,Rabinovici:2025otw,Muck:2022xfc}.
Krylov methods have been widely used in conformal and scalar field theories \cite{Dymarsky:2021bjq,Avdoshkin:2022xuw,Camargo:2022rnt}, as well as in studies of operator entanglement \cite{Patramanis:2021lkx}, topological phases \cite{Caputa:2022eye}, and quantum chaos \cite{Erdmenger:2023wjg}. People have also looked at chemical potentials in Schr"odinger field theory \cite{He:2025guu} and geometric phases under adiabatic evolution \cite{Zheng:2026vne}. Cosmological particle production provides another natural setting to compare Krylov complexity with particle number \cite{Adhikari:2022oxr,Li:2024kfm}. In our previous work, we studied thermal effects during inflation and subsequent expansion \cite{Li:2024ljz,Li:2024iji,Zhai:2024odw}, along with sound-speed effects on quantum correlations of cosmological perturbations \cite{Liu:2025caj,Liu:2026mzz}. More recently, we investigated oscillatory dynamics in two-field inflation \cite{Li:2026cry} and the link between particle spectra and pair-number complexity after inflation \cite{Li:2026uni}. For a single bosonic pair starting from the vacuum, the Lanczos index counts pairs and the complexity matches the mean occupation, though this equality can break down for inequivalent wave packets \cite{Ma:2026ksc}. Related work has explored Krylov geometry \cite{Caputa:2021sib,Zhai:2024tkz}, modular evolution \cite{Caputa:2023vyr}, and purification complexity \cite{Das:2024zuu}. Below, we extend the single-pair analysis to fermions and compare two evolutions with the same reduced state.

In this work, we compare two independent pairs with equal couplings and detunings $(u,u)$ and $(u,-u)$, where each Hamiltonian generates its own Lanczos basis from the same product vacuum. Flipping the sign of one detuning leaves both right-mode occupations unchanged, yet it alters a joint pair correlation and can make the two global complexities differ. By superadditivity, the global complexity is at least the sum of the single-pair values \cite{Murugan:2026wss}, and we bound the extra contribution using the overlap between the two single-pair states. For fermions, this excess is simply the probability of the antisymmetric one-pair state. The gap remains even after we fix the evolution time to match the Unruh spectrum at zero detuning. We then examine how much a fixed complexity reveals about entanglement. For identical bosonic channels, the collective Lanczos index tracks only the total pair number and cannot tell which channels hold the pairs; this missing information explains why the right--left entanglement entropy grows in the Poisson limit.

This paper is organized as follows. In Sec.~\ref{Standard bosonic and fermionic Unruh effects}, we will briefly review the standard Unruh effects for bosonic and fermionic modes. In Sec.~\ref{sec:generalized-bogoliubov}, we will derive the generalized Bogoliubov transformations and give their matching condition with quantum field theory. In Sec.~\ref{sec:generalized-unruh-temperature}, we will investigate the mean occupation, modular spectrum and spectral temperature in terms of these coefficients. In Sec.~\ref{krylov complexity and fisher metric}, we will study Krylov complexity, the Fubini--Study metric and the effects of the relative phase. In Sec.~\ref{sec:ucl_classical_limit}, we will investigate the dilute and collective Poisson limits of bosonic pairs and their corresponding information geometry. Finally, we will give our conclusions and outlook in Sec.~\ref{sec:conclusions}.

\section{Standard bosonic and fermionic Unruh effects}
\label{Standard bosonic and fermionic Unruh effects}

In a Rindler wedge, the boost generator governs the thermal state of the Minkowski vacuum \cite{Bisognano:1975ih,Bisognano:1976za,Sewell:1982zz}.
The equilibrium condition refers to this choice of time evolution \cite{Haag:1967sg}.
The relation between modular flow and spacetime symmetries also enters the study of entanglement in conformal field theory \cite{Casini:2011kv}.
We review the mode conventions and the bosonic and fermionic spectra used for our calibration \cite{Takagi:1986kn,BirrellDavies}.

\subsection{Physical picture}

The physical origin of the Unruh effect can be understood as follows. The accelerated observer is confined to one Rindler wedge, which restricts the accessible field degrees of freedom to a subset of the full system. To describe this effect in $(1+1)$-dimensional Minkowski spacetime, we introduce the right-wedge Rindler coordinates $t=\rho\sinh(a\tau)$ and $x=\rho\cosh(a\tau)$ with $\rho>0$. The line element becomes $ds^2=-a^2\rho^2 d\tau^2+d\rho^2$.  Here $a$ is the proper acceleration on the trajectory $\rho=1/a$, along which $\tau$ measures proper time. The two wedges are causally disconnected. Tracing over the inaccessible partner in the Minkowski vacuum gives a thermal spectrum at the Unruh temperature $T_U=\frac{a}{2\pi}$. The two sectors share this temperature but obey different statistics. In the bosonic case, positive- and negative-frequency modes mix through a noncompact SU$(1,1)$ Bogoliubov transformation, giving Bose--Einstein occupation numbers. By contrast, fermionic particle--antiparticle mixing is governed by a compact SU$(2)$ rotation and yields Fermi--Dirac occupation numbers. These two structures form the basis for our generalized construction below.

The distinction between accessible and inaccessible modes also arises in studies of black hole entanglement \cite{Wu:2023spa,Liu:2025hcx}.
Related work has examined how dark matter and Lorentz violation affect entanglement and coherence in curved spacetime \cite{Wu:2025ncd,Liu:2024wpa}.
For observers in relative motion, the choice of accessible modes also matters for entanglement and for correlations in quantum networks \cite{Li:2026wbt,Li:2026xjm}.

\subsection{Bosonic Unruh transformation}

We first consider the bosonic Unruh transformation. Let $a_R$ and $a_L$ denote the Unruh annihilation operators of positive Minkowski frequency in the selected pair sector. They annihilate the Minkowski
vacuum. The operators $b_R$ and $b_L$ refer to the right- and left-Rindler modes, respectively. With a convenient phase convention, the standard bosonic Unruh map reads
\begin{equation}
    \begin{split}
        \Xi_B^{\bigl(U\bigr)}=
        \begin{pmatrix}
        a_R\\[1mm]
        a_L^\dagger
        \end{pmatrix}
        =
        S_{U,B}
        \begin{pmatrix}
        b_R\\[1mm]
        b_L^\dagger
        \end{pmatrix},
        \qquad
        S_{U,B}=
        \begin{pmatrix}
        \alpha^B_{U,k} & \beta^B_{U,k}\\
        \beta^{B*}_{U,k} & \alpha^{B*}_{U,k}
        \end{pmatrix},
    \end{split}
    \label{eq:bosonic-unruh-map}
\end{equation}
in which the off-diagonal entries mix annihilation and creation operators across the horizon. The creation operator in the partner wedge is the term that survives when the transformation is inverted and the right-wedge annihilation operator acts on the Minkowski vacuum. Its coefficient therefore fixes the occupation measured by the accelerated observer. The squeezing amplitude is fixed by $\tanh r_{U,k}=e^{-\pi\omega_k/a}$. With phase $\phi_{B,k}$, the coefficients are $\alpha^B_{U,k}=\cosh r_{U,k}$ and $\beta^B_{U,k}=e^{i\phi_{B,k}}\sinh r_{U,k}$. Preserving the bosonic commutators requires $|\alpha^B_{U,k}|^2-|\beta^B_{U,k}|^2=1$. The squared amplitude ratio is $e^{-2\pi\omega_k/a}$, which fixes the Bose--Einstein mean at $T_U$.
Equivalently, the Minkowski vacuum in a fixed bosonic pair sector can be written as a two-mode squeezed state,
\begin{equation}
    \begin{split}
        |0_M\rangle_B
        =
        \frac{1}{\cosh r_{U,k}}
        \sum_{n=0}^{\infty}
        \biggl(-e^{i\phi_{B,k}}\tanh r_{U,k}\biggr)^n
        |n_R,n_L\rangle,
    \end{split}
    \label{eq:bosonic-unruh-vacuum}
\end{equation}
which makes the entanglement between the left and right wedges manifest \cite{Ueda:2021nln,Longhi:2011zj,Valdivia-Mera:2020nko,Alsing:2003es}. Each basis vector $|n_R,n_L\rangle$ contains the same number of excitations in the two wedges. A measurement of the occupation in one wedge thus fixes its partner's occupation, even though the outcome in either wedge alone fluctuates.  Tracing over the left wedge yields the reduced state in the right wedge,
\begin{equation}
    \begin{split}
        \rho^B_{R,U}
        =
        \biggl(1-e^{-2\pi\omega_k/a}\biggr)
        \sum_{n=0}^{\infty}
        e^{-2\pi n\omega_k/a}\,
        |n_R\rangle\langle n_R|,
    \end{split}
    \label{eq:bosonic-reduced-state}
\end{equation}
with geometric weights obtained by tracing over the orthogonal left-wedge states. The physical interpretation is straightforward. The bosonic pair Hilbert space is infinite-dimensional, so arbitrarily many particle pairs can be excited above the Rindler vacuum. Thus, the Rindler observer detects a nonzero mean occupation number $N^B_{U,k} = \langle 0_M|\, b_R^\dagger b_R\,|0_M\rangle = |\beta^B_{U,k}|^2 = \frac{1}{e^{2\pi\omega_k/a}-1}$. The noncompact nature of SU$(1,1)$ is directly reflected in the unbounded bosonic occupation
spectrum.

\subsection{Fermionic Unruh transformation}
We next turn to the fermionic case. The quantization of Dirac fields in Rindler spacetime shows that the Minkowski vacuum appears as a thermal distribution of fermionic excitations to a uniformly accelerated observer \cite{Soffel:1980kx,Alsing:2006cj,Takagi:1986kn}. Let $c_R$ denote the annihilation operator for a right-Rindler particle mode and $d_L$ the annihilation operator for a left-Rindler antiparticle mode. In a fixed Unruh--Rindler frequency sector, the fermionic Bogoliubov transformation may be written as
\begin{equation}
    \begin{split}
        \Xi_F^{\bigl(U\bigr)}=
        \begin{pmatrix}
        C_R\\[1mm]
        D_L^\dagger
        \end{pmatrix}
        =
        S_{U,F}
        \begin{pmatrix}
        c_R\\[1mm]
        d_L^\dagger
        \end{pmatrix},
        \qquad
        S_{U,F}=
        \begin{pmatrix}
        \alpha^F_{U,k} & \beta^F_{U,k}\\
        -\beta^{F*}_{U,k} & \alpha^{F*}_{U,k}
        \end{pmatrix},
    \end{split}
    \label{eq:fermionic-unruh-map}
\end{equation}
where $C_R$ and $D_L$ annihilate the Minkowski vacuum. The mixing angle obeys $\tan\theta_{U,k}=e^{-\pi\omega_k/a}$, so that $\alpha^F_{U,k}=\cos\theta_{U,k}$ and $\beta^F_{U,k}=e^{i\phi_{F,k}}\sin\theta_{U,k}$. The phase $\phi_{F,k}$ fixes the relative phase of the pair components. Preserving the canonical anticommutators requires $|\alpha^F_{U,k}|^2+|\beta^F_{U,k}|^2=1$. The squared amplitude ratio remains $e^{-2\pi\omega_k/a}$, giving the Fermi--Dirac mean at the same temperature $T_U$.
Pauli exclusion restricts the fermionic particle--antiparticle pair sector to a finite-dimensional two-level system. In the single-frequency, single-spin pair sector, the Minkowski vacuum takes the familiar entangled form \cite{Soffel:1980kx,Alsing:2006cj,Terashima:1999xp} $|0_M\rangle_F = \cos\theta_{U,k}\,|0_R,0_L\rangle - e^{i\phi_{F,k}}\sin\theta_{U,k}\,|1_R,1_L\rangle$, since Pauli exclusion leaves only the vacuum and one occupied pair. Tracing out the left wedge gives $\rho^F_{R,U} = \biggl(1-N^F_{U,k}\biggr)|0_R\rangle\langle 0_R| + N^F_{U,k}|1_R\rangle\langle 1_R|$, where the probability of occupying the right mode is $N^F_{U,k} = \langle 0_M|\, c_R^\dagger c_R\,|0_M\rangle = |\beta^F_{U,k}|^2 = \frac{1}{e^{2\pi\omega_k/a}+1}$. Just like the bosonic case, tracing out the partner mode leaves a mixed reduced state. Pauli exclusion limits the fermionic occupation to $0\leq N_F\leq1$. This bound comes from the compact $SU(2)$ structure, not particle-number conservation.

\subsection{Unified viewpoint}
\label{unified viewpoint}
Both statistics share the ratio $q_{U,k} := \bigl| \frac{\beta_{U,k}}{\alpha_{U,k}} \bigr|^2 = e^{-2\pi\omega_k/a}$. The sign in the canonical normalization distinguishes the two sectors. We write $|\alpha_{U,k}|^2-\sigma |\beta_{U,k}|^2=1$, with $\sigma=+1$ for bosons and $\sigma=-1$ for fermions. Solving for the mean gives $N_{U,k}^{(\sigma)} = |\beta_{U,k}|^2 = \frac{1}{e^{2\pi\omega_k/a}-\sigma}$.
We use these two spectra as the zero-detuning reference for the pair Hamiltonians below.

\section{Generalized bosonic and fermionic Bogoliubov dynamics}
\label{sec:generalized-bogoliubov}

We describe bosonic and fermionic pairs with a common notation.
The two canonical groups are $SU(1,1)$ and $SU(2)$, respectively.
We first derive the Bogoliubov coefficients for the pair Hamiltonians.
We then state the conditions under which these coefficients agree with those obtained from field modes \cite{Ma:2026ksc}.
For bosons, the same mixing of creation and annihilation operators describes squeezing in quantum optics \cite{Caves:1981hw}.
The complex Bogoliubov ratio determines the reduced spectrum and entropy of a two-mode squeezed vacuum \cite{Liu:2026cxb}.

\subsection{Unified canonical transformation}
\label{subsec:unified-canonical-matrix}

Here, $\Xi_\sigma$ denotes the corresponding two-component Nambu vector from Sec.~\ref{Standard bosonic and fermionic Unruh effects}. The generalized pair transformation is written as $\Xi_\sigma(t) = S_\sigma(t)\, \Xi_\sigma(0)$, with the matrix
\begin{equation}
    \begin{split}
        S_\sigma\bigl(t\bigr)
        =
        \begin{pmatrix}
        \widetilde{\alpha}_\sigma\bigl(t\bigr)
        &
        \widetilde{\beta}_\sigma\bigl(t\bigr)
        \\[1mm]
        \sigma\widetilde{\beta}^{*}_\sigma\bigl(t\bigr)
        &
        \widetilde{\alpha}^{*}_\sigma\bigl(t\bigr)
        \end{pmatrix},
    \end{split}
    \label{eq:unified-Ssigma}
\end{equation}
where the tilde distinguishes the generalized coefficients from the stationary Unruh coefficients introduced in Sec.~\ref{Standard bosonic and fermionic Unruh effects}, $\sigma=1$ denotes the bosonic Unruh map \eqref{eq:bosonic-unruh-map} and $\sigma=-1$ represents the fermionic map \eqref{eq:fermionic-unruh-map}. It is convenient to introduce the statistics-dependent metric $\mathcal J_\sigma=\operatorname{diag}(1,-\sigma)$. Preservation of the bosonic canonical commutation relations or the
fermionic canonical anticommutation relations is then expressed in the
single form $S_\sigma^\dagger \mathcal J_\sigma S_\sigma = \mathcal J_\sigma$, or equivalently $\bigl|\tilde{\alpha}_\sigma\bigr|^2-\sigma|\widetilde{\beta}_\sigma|^2=1$. 
For $\sigma=+1$, $\mathcal J_{+}=\operatorname{diag}(1,-1)$ and the canonical condition reduces to the $SU(1,1)$ pseudo-unitarity condition. For $\sigma=-1$, one has $\mathcal J_{-}=\mathbb I$, and the same condition becomes the ordinary $SU(2)$ unitarity relation. Thus, the sign of $\sigma$ directly distinguishes the noncompact bosonic and compact fermionic canonical geometries. the canonical normalization will play a central role below. However, canonical normalization alone only ensures that $S_\sigma$ preserves the canonical commutation relations (CCR) for bosons or the canonical anticommutation relations (CAR) for fermions. It does not by itself guarantee that the coefficients $(\widetilde{\alpha}_\sigma,\widetilde{\beta}_\sigma)$ correspond to the Bogoliubov coefficients of a specific quantum field theory. We present the matching condition in Sec.~\ref{subsec:field-theoretic-admissibility}.

\subsection{Local generator and quadratic pair Hamiltonian}
\label{subsec:local-generator}
Before relating the Bogoliubov transformation (BT) of the Hamiltonian to the BT of the Unruh effect, we first introduce the local generator and its corresponding quadratic Gaussian-type Hamiltonian. For any differentiable canonical transformation $S_\sigma(t)$, we define its local generator by $M_\sigma(t) = i\dot S_\sigma(t) S_\sigma^{-1}(t)$, where the dot denotes differentiation with respect to the evolution parameter. Canonical normalization gives $S_\sigma^{-1}=\mathcal J_\sigma S_\sigma^\dagger\mathcal J_\sigma$. Substitution yields
\begin{equation}
    \begin{split}
        M_\sigma\bigl(t\bigr)
        =
        \begin{pmatrix}
        u_\sigma\bigl(t\bigr) & g_\sigma\bigl(t\bigr)
        \\[1mm]
        -\sigma g_\sigma^{*}\bigl(t\bigr) & -u_\sigma\bigl(t\bigr)
        \end{pmatrix},
    \end{split}
    \label{eq:unified-generator-matrix}
\end{equation}
in which the diagonal term controls phase evolution and the off-diagonal term mixes the two modes. Explicitly, $u_\sigma=i(\dot{\widetilde{\alpha}}_\sigma\widetilde{\alpha}^{*}_\sigma-\sigma\dot{\widetilde{\beta}}_\sigma\widetilde{\beta}^{*}_\sigma)$, and $ g_\sigma=i(\widetilde{\alpha}_\sigma\dot{\widetilde{\beta}}_\sigma-\widetilde{\beta}_\sigma\dot{\widetilde{\alpha}}_\sigma
)$. Differentiating the canonical normalization with respect to $t$ shows that $u_\sigma=u_\sigma^*$, which is required by the Hermiticity of the corresponding pair Hamiltonian. To unify the bosonic and fermionic pair algebras, we denote their generators collectively by $\mathcal G_{0,\pm}^{(\sigma)}$. The relation $[\mathcal G_0^{(\sigma)},\mathcal G_\pm^{(\sigma)}]=\pm\mathcal G_\pm^{(\sigma)}$ shows that each ladder operation changes the eigenvalue of $\mathcal G_0^{(\sigma)}$ by one. Statistics enters through the second commutator, $[\mathcal G_-^{(\sigma)},\mathcal G_+^{(\sigma)}]=2\sigma\mathcal G_0^{(\sigma)}$. Its sign distinguishes the unbounded bosonic pair ladder from the two accessible fermionic pair states in this representation. For $\sigma=+1$, defining $\mathcal{G}^{(+)}_a\equiv K_a$ gives $[K_0,K_\pm]=\pm K_\pm$ and $[K_-,K_+]=2K_0$, which is the $su(1,1)$ algebra. For $\sigma=-1$, identifying $\mathcal{G}^{(-)}_a\equiv J_a$ gives $[J_0,J_\pm]=\pm J_\pm$ and $[J_-,J_+]=-2J_0$, which is equivalent to $[J_+,J_-]=2J_0$ and represents the $su(2)$ algebra. Thus, the statistics parameter $\sigma$ interpolates algebraically between the noncompact $su(1,1)$ and compact $su(2)$ pair sectors. Based on the unified commutation relations, the most general Hermitian quadratic Hamiltonian can be written as
\begin{equation}
    \begin{split}
        H_\sigma\bigl(t\bigr)
        =
        2u_\sigma\bigl(t\bigr)\mathcal{G}^{\bigl(\sigma\bigr)}_0
        +
        g_\sigma\bigl(t\bigr)\mathcal{G}^{\bigl(\sigma\bigr)}_+
        +
        g_\sigma^*\bigl(t\bigr)\mathcal{G}^{\bigl(\sigma\bigr)}_-,
    \end{split}
    \label{eq:unified-pair-H}
\end{equation}
in which the diagonal term sets the detuning and the two ladder operators create and annihilate pairs. Starting from the vacuum, the diagonal term alone can change only the overall phase. Once the coupling creates a superposition of pair states, the same term changes their relative phases and hence the interference between successive transitions. Here $u_\sigma(t)\in\mathbb{R}$, while $g_\sigma(t)$ can be complex. Because any $c$-number term $c\mathbb I$ drops out of the commutation relations, the Heisenberg equations reproduce the matrix generator above. The quadratic pair Hamiltonian and the generalized Bogoliubov matrix therefore describe the same canonical dynamics. For the bosonic branch, we could define $\sigma=+1$ and
$\mathcal{G}^{(+)}_a\equiv K_a$, Eq.~\eqref{eq:unified-pair-H}
reduces to $H_B\bigl(t\bigr) = 2u_B\bigl(t\bigr)K_0 + g_B\bigl(t\bigr)K_+ + g_B^*\bigl(t\bigr)K_-$, which allows arbitrarily many pairs on the noncompact ladder. This is the generalized $SU(1,1)$ pair Hamiltonian considered in our previous non-inertial Krylov construction
\cite{Ma:2026ksc}. For the fermionic branch, we set $\sigma=-1$ and $\mathcal{G}^{(-)}_a\equiv J_a$. The Hamiltonian then reads $H_F\bigl(t\bigr) = 2u_F\bigl(t\bigr)J_0 + g_F\bigl(t\bigr)J_+ + g_F^*\bigl(t\bigr)J_-$, using $J_0=\frac{1}{2}\bigl(c_R^\dagger c_R+d_L^\dagger d_L-1\bigr)$, $J_+=c_R^\dagger d_L^\dagger$ and $J_-=d_Lc_R$.   
In terms of the original field operators, this Hamiltonian becomes
\begin{equation}
    \begin{split}
        H_F\bigl(t\bigr)
        =
        u_F\bigl(t\bigr)
        \biggl(
        c_R^\dagger c_R+d_L^\dagger d_L-1
        \biggr)
        +
        g_F\bigl(t\bigr)c_R^\dagger d_L^\dagger
        +
        g_F^*\bigl(t\bigr)d_Lc_R,
    \end{split}
    \label{eq:fermionic-pair-H-explicit}
\end{equation}
where the constant fixes the vacuum energy and drops out of the Heisenberg equations. The commutators are $[c_R,H_F]=u_F c_R+g_F d_L^\dagger$ and $[d_L^\dagger,H_F]=g_F^*c_R-u_F d_L^\dagger$. They close on the operator doublet, giving
\begin{equation}
    \begin{split}
        i\frac{d}{dt}
        \begin{pmatrix}
        c_R\\
        d_L^\dagger
        \end{pmatrix}
        =
        \begin{pmatrix}
        u_F & g_F\\
        g_F^* & -u_F
        \end{pmatrix}
        \begin{pmatrix}
        c_R\\
        d_L^\dagger
        \end{pmatrix},
    \end{split}
    \label{eq:fermionic-Nambu-evolution}
\end{equation}
which corresponds to the $\sigma=-1$ branch of the unified Nambu-space generator $M_\sigma$.  It describes the Heisenberg evolution of the operator doublet $(c_R,d_L^\dagger)^T$. The same quadratic Hamiltonian can also be represented directly in the even-parity physical pair subspace $\mathcal{H}_{F}^{\rm even} = {\rm span} \bigl\{ |0_R,0_L\rangle,\, |1_R,1_L\rangle \bigr\}$. In this ordered basis, $H_F^{(\mathrm{pair})}$ has diagonal entries $-u_F$ and $u_F$ for the vacuum and the occupied pair, respectively. Its upper and lower off-diagonal entries are $g_F^*$ and $g_F$. This matrix acts on state amplitudes, whereas the Nambu generator in \eqref{eq:fermionic-Nambu-evolution} acts on operators through commutators. The two matrix representations are related by $H_F^{(\mathrm{pair})}= \sigma_x M_F \sigma_x$, where $\sigma_x$ is the Pauli-$x$ matrix and $M_F$ comes from Eq.~\eqref{eq:fermionic-Nambu-evolution}. Consequently, both representations have the same characteristic frequency $\Omega_F = \sqrt{u_F^2+|g_F|^2}$, and the same eigenvalues $\pm\Omega_F$. Thus, we see that the Nambu and even-parity Hamiltonian matrices provide two different representations of the same physical system. In the even-parity particle--antiparticle pair sector, the operator $J_+$ acts as $J_+\vert{}0_R,0_L\rangle=\vert{}1_R,1_L\rangle$ and $J_+\vert{}1_R,1_L\rangle=0$, where the second relation follows from the Pauli exclusion principle. Next, we use the unified quadratic Hamiltonian to derive the generalized Bogoliubov transformation for both bosonic and fermionic modes.

\subsection{Constant generators and exact generalized coefficients}
\label{subsec:constant-generators}
Krylov methods also apply to time-dependent generators \cite{Takahashi:2024hex,FarajiAstaneh:2026aks}, including time-dependent optical Hamiltonians \cite{Chowdhury:2024qaj}.
Here we keep the generator fixed so that one Lanczos basis describes the evolution from the vacuum.
In this paper, we will assume that $u_\sigma$ and $g_\sigma$ are constants. Thus, the unified generator introduced above satisfies $M_\sigma^2 = \bigl( u_\sigma^2-\sigma |g_\sigma|^2 \bigr)\mathbb I$. The sign of this scalar determines whether the propagator grows hyperbolically, is linear in time, or oscillates. The propagator is $S_\sigma(t)=e^{-iM_\sigma t}$, with $S_\sigma(0)=\mathbb I$. 
The bosonic construction has already been analyzed in detail in our recent study of observer-dependent Krylov dynamics in non-inertial quantum systems \cite{Ma:2026ksc}. In particular, the competition between the diagonal detuning term and the off-diagonal pair-production term produces hyperbolic, critical, and bounded regimes in the noncompact $SU(1,1)$ sector \cite{Ma:2026ksc}. Therefore, we summarize the bosonic results in the following section to compare them with the fermionic case.

\subsubsection{Bosonic branch: brief recap}
\label{subsubsec:bosonic-recap}

For the bosonic sector, $\sigma=+1$, and the matrix \eqref{eq:unified-generator-matrix} will become 
$M_B^2=\bigl(u_B^2-|g_B|^2\bigr)$. And we also introduce $\Delta_B=|g_B|^2-u_B^2$, 
one obtains the three regimes $\Delta_B>0$, $\Delta_B=0$, and $\Delta_B<0$, which correspond to hyperbolic growth, the critical point, and bounded oscillatory evolution, respectively \cite{Ma:2026ksc}. For completeness, the generalized bosonic Bogoliubov coefficients are given by
\begin{equation}
    \begin{split}
        \widetilde{\alpha}_B\bigl(t\bigr)=
        \begin{cases}
        \displaystyle
        \cosh\bigl(\lambda_B t\bigr)
        -i\,\frac{u_B}{\lambda_B}
        \sinh\bigl(\lambda_B t\bigr),
        & |g_B|>|u_B|,
        \\[2mm]
        \displaystyle
        1-iu_B t,
        & |g_B|=|u_B|,
        \\[2mm]
        \displaystyle
        \cos\bigl(\Omega_B t\bigr)-
        i\,\frac{u_B}{\Omega_B}
        \sin\bigl(\Omega_B t\bigr),
        & |g_B|<|u_B|,
        \end{cases},
    \end{split}
    \label{eq:bosonic-alpha-recap}
\end{equation}
with the diagonal amplitude tracking the initial mode. The three branches follow from the sign of $|g_B|^2-u_B^2$. At the threshold, the generator squares to zero and the exponential terminates at first order in time, so the linear solution connects the two regimes continuously. The amplitude for mixing with its partner is
\begin{equation}
    \begin{split}
        \widetilde{\beta}_B\bigl(t\bigr)=
        \begin{cases}
        \displaystyle
        -i\,\frac{g_B}{\lambda_B}
        \sinh\bigl(\lambda_B t\bigr),
        & |g_B|>|u_B|,
        \\[2mm]
        \displaystyle
        -ig_B t,
        & |g_B|=|u_B|,
        \\[2mm]
        \displaystyle
        -i\,\frac{g_B}{\Omega_B}
        \sin\bigl(\Omega_B t\bigr),
        & |g_B|<|u_B|,
        \end{cases},
    \end{split}
    \label{eq:bosonic-beta-recap}
\end{equation}
with $\lambda_B=\sqrt{|g_B|^2-u_B^2}$ and $\Omega_B=\sqrt{u_B^2-|g_B|^2}$. The ratio $\sinh(\lambda_B t)/\lambda_B$ on the growing branch and $\sin(\Omega_B t)/\Omega_B$ on the oscillatory branch both tend to $t$ at threshold. Thus the apparent poles in the mixing amplitude are removable, and the mean occupation there grows quadratically. 
These expressions satisfy $|\widetilde{\alpha}_B|^2 - |\widetilde{\beta}_B|^2 = 1$. When $u_B=0$, the bosonic Bogoliubov transformation reduces to the standard case, namely $\widetilde{\alpha}_B=\cosh(\vert{}g_B\vert{}t)$ and $\widetilde{\beta}_B=-i\sinh(\vert{}g_B\vert{}t)$, where $\vert{}g_B\vert{}t$ plays the role of the squeezing parameter $r_k$. In addition, we find a new localization mechanism for Krylov complexity when $\vert{}g_B\vert{}<\vert{}u_B\vert{}$, even when the acceleration is very large. This behavior comes from the competition between $u_B$ and $g_B$, as shown in the third case of Eq.~\eqref{eq:bosonic-alpha-recap}. Further details, including the derivation, physical interpretation, and evolution behavior of Eqs.~\eqref{eq:bosonic-alpha-recap}-\eqref{eq:bosonic-beta-recap}, can be found in Ref.~\cite{Ma:2026ksc}. 

\subsubsection{Fermionic branch: compact \texorpdfstring{$SU(2)$}{SU(2)} dynamics}
\label{subsubsec:fermionic-generalized-coefficients}
In this section, we follow the method of~\cite{Ma:2026ksc} to derive the generalized Bogoliubov transformation for the fermionic branch from the CAR. In the most intuitive physical picture, the left- and right-wedge Rindler modes correspond to a particle--antiparticle pair via the Bogoliubov--Valatin construction \cite{Bogolyubov:1958km,Valatin:1958ja}. Related $SU(2)$ structures also appear in group-theoretic descriptions of fermionic thermal and entangled states. Within this fermionic Bogoliubov dynamics, the Minkowski--Rindler transformation mixes the particle and antiparticle modes. Fermionic quantum fields in accelerated frames and the corresponding Unruh effect have been studied extensively in Refs.~\cite{Soffel:1980kx,Takagi:1986kn,Alsing:2006cj,Crispino:2007eb}. For $\sigma=-1$, the generator in \eqref{eq:unified-generator-matrix} has diagonal entries $u_F$ and $-u_F$ and conjugate off-diagonal entries $g_F$ and $g_F^*$. Hermiticity requires $u_F\in\mathbb R$ and permits a complex $g_F$. Since $M_F^2=\Omega_F^2\mathbb I$, the even powers in the exponential sum to a cosine and the odd powers give a sine. The resulting rotation is $S_F(t)=\mathbb I\cos\bigl(\Omega_Ft\bigr)-i(M_F/\Omega_F)\sin\bigl(\Omega_Ft\bigr)$. Reading off its first row gives
\begin{equation}
    \begin{split}
        \widetilde{\alpha}_F\bigl(t\bigr)
        =
        \cos\bigl(\Omega_F t\bigr)
        -
        i\frac{u_F}{\Omega_F}
        \sin\bigl(\Omega_F t\bigr),\qquad \widetilde{\beta}_F\bigl(t\bigr)
        =
        -i\frac{g_F}{\Omega_F}
        \sin\bigl(\Omega_F t\bigr),
    \end{split}
    \label{eq:alphaF-generalized}
\end{equation}
where the detuning contributes to the phase of the diagonal amplitude and the coupling fixes the transition amplitude. 
It is straightforward to show that $\vert{}\widetilde{\alpha}_F(t)\vert{}^2+\vert{}\widetilde{\beta}_F(t)\vert{}^2=1$. This identity is the fermionic counterpart of the bosonic $SU(1,1)$ normalization and is fixed by the preservation of the CAR \cite{Bogolyubov:1958km,Valatin:1958ja,Takagi:1986kn}. As in the bosonic sector, the Bogoliubov transformation reduces to the standard case when $u_F=0$ \cite{Soffel:1980kx,Takagi:1986kn,Alsing:2006cj,Crispino:2007eb}, namely $\widetilde{\alpha}_F=\cos(\vert{}g_F\vert{}t)$ and $\widetilde{\beta}_F=-i\sin(\vert{}g_F\vert{}t)$. Here, $\vert{}g_F\vert{}t$ again plays the role of the squeezing parameter, as in~\cite{Ma:2026ksc}. Another important quantity is the particle number density in the SU$(2)$ sector, given by $|\widetilde{\beta}_F(t)|^2 = \frac{|g_F|^2} {u_F^2+|g_F|^2} \sin^2(\Omega_F t)$, which implies $0 \le |\widetilde{\beta}_F(t)|^2 \le \frac{|g_F|^2} {u_F^2+|g_F|^2} \le 1$. Thus, in contrast to the noncompact bosonic branch reviewed in Ref.~\cite{Ma:2026ksc}, the generalized fermionic transition probability is necessarily bounded. This behavior reflects the compact $SU(2)$ structure and the finite-dimensional fermionic pair sector, so the particle number remains finite. Here, we also see that $\Omega_F^2=\vert{}g_F\vert{}^2+u_F^2>0$ ($\sigma=-1$), which marks a clear difference from the bosonic sector. Because $\Omega_F$  positive, the Krylov complexity is always bounded by the compact SU$(2)$ structure \cite{Takagi:1986kn}, as we confirm below. The physical even-parity sector is connected to the pair--antipair sector by the Pauli matrix $\sigma_x$, and both share the same Hamiltonian structure. As shown in our previous work \cite{Zhai:2025abc,Zhai:2024tkz,Zhai:2024odw}, the wave function is determined by the Hamiltonian, and the Bogoliubov transformation is also derived from it \cite{Liu:2026cxb,Ma:2026ksc}. Consequently, the even-parity SU$(2)$ sector shares the same Bogoliubov transformation as our pair--antipair sector, although their generators are distinct.

The occupation probability of the excited particle--antiparticle pair state is therefore $P_1^F(t) = |\widetilde{\beta}_F(t)|^2$. This identity leads directly to the fermionic Krylov construction below. Related Krylov-complexity analyses of fermionic and bosonic Gaussian states based on covariance matrices can be found in Ref.~\cite{Adhikari:2023evu}, while the bosonic non-inertial pair correspondence was given in Ref.~\cite{Ma:2026ksc}. For later convenience, we define the generalized fermionic Bogoliubov ratio $q_F(t) \equiv \bigl| \frac{\widetilde{\beta}_F(t)} {\widetilde{\alpha}_F(t)} \bigr|^2$. Substituting the amplitudes in \eqref{eq:alphaF-generalized} gives $q_F\bigl(t\bigr) = \frac{ |g_F|^2\sin^2\bigl(\Omega_F t\bigr) }{ u_F^2 + |g_F|^2\cos^2\bigl(\Omega_F t\bigr) }$, in which the numerator and denominator are proportional to the occupied and empty probabilities, respectively. 
Unlike the standard stationary Unruh ratio, this generalized ratio can exceed unity. When $\vert{}\widetilde{\beta}_F(t)\vert{}^2>\frac12$, we obtain $q_F(t)>1$. This regime corresponds to population inversion in the effective two-level fermionic pair sector. This point applies only to the generalized canonical dynamics itself. Whether a given trajectory $q_F(t)$ has a valid non-inertial QFT interpretation must be checked independently from the underlying Dirac mode functions.

The statistics-dependent difference can be summarized as follows. The bosonic noncompact $SU(1,1)$ sector has hyperbolic, critical, and bounded regimes \cite{Ma:2026ksc}. Its group structure does not conserve particle number, so arbitrarily many particles can be generated. By contrast, a nontrivial constant fermionic $SU(2)$ generator produces only the bounded regime. The oscillation frequency and the maximum transition probability both follow from the amplitudes in \eqref{eq:alphaF-generalized}.

\subsection{Field-theoretic criterion for a generalized Rindler Bogoliubov map}
\label{subsec:field-theoretic-admissibility}

Before interpreting $\widetilde{\alpha}_{\sigma}$ and $\widetilde{\beta}_{\sigma}$ as generalized Rindler or Unruh Bogoliubov coefficients, we must clarify an important distinction. The unified canonical condition only guarantees that the transformation preserves the bosonic canonical commutation relations for $\sigma=+1$, or the fermionic canonical anticommutation relations for $\sigma=-1$. Recall also that our generalized Bogoliubov transformation is derived from the Hamiltonian \cite{Ma:2026ksc}, rather than from the mode decomposition of a scalar or Dirac field in an accelerated frame. In quantum field theory (QFT), the Bogoliubov transformations for scalar or Dirac modes are fixed by expanding the positive-frequency Minkowski modes in terms of Unruh--Rindler modes. Specifically, the bosonic coefficients are obtained from the Klein--Gordon inner product \cite{Fulling:1972md,Davies:1974th,Unruh:1976db}, while the fermionic ones follow from the Dirac inner product \cite{Takagi:1986kn,Soffel:1980kx,Alsing:2006cj}.

Let $S_\sigma^{\rm gen}$ and $S_\sigma^{\rm QFT}$ denote the canonical transformations obtained from the pair Hamiltonian and the field mode functions, respectively. We assume that the selected pair sector remains closed under the full field transformation. In the stationary Unruh problem, we have $\Xi_U=S_{U,\sigma}\Xi_{\rm Rin}$. In the generalized case, we use
$\Xi_{\rm out}=S_\sigma^{\rm gen}\Xi_{\rm in}$. When the input and output bases are identified with the Unruh and Rindler bases, respectively, the matching condition at the stationary point is
\begin{equation*}
S_\sigma^{\rm gen}(t_*)=S_{U,\sigma}^{-1},
\qquad
\widetilde\alpha_\sigma(t_*)=\alpha_{U,\sigma}^*,
\qquad
\widetilde\beta_\sigma(t_*)=-\beta_{U,\sigma}.
\end{equation*}
The mode phases must agree for this identification.
Matching $|\widetilde\beta_\sigma|^2$ alone fixes
the occupation number. For both descriptions, we define $M_\sigma^X=i\dot S_\sigma^X(S_\sigma^X)^{-1}$, where $X={\rm gen},{\rm QFT}$. If the generators and their initial conditions coincide in the same basis and evolution parameter, the two Bogoliubov transformations coincide. This follows from the uniqueness of the evolution equation $i\dot S_\sigma^X=M_\sigma^X S_\sigma^X$. The stationary Unruh transformation supplies a reference at one calibrated point. 

Projecting the field transformation onto two modes can discard mixing with other modes.
The closure of the selected sector must therefore be checked independently. Wave packets in moving cavities provide examples of such mode mixing \cite{Bruschi:2012uf,Friis:2013eva}.
Cavity motion can generate entanglement between modes \cite{Friis:2012tb} or degrade the entanglement of selected fermionic modes \cite{Friis:2011yd}.

\section{Pair spectra and the Unruh calibration}
 \label{sec:generalized-unruh-temperature}
 
We first compute the occupation and the reduced state of each right mode.
We then use the stationary Unruh spectrum to set the model time at zero detuning.

 \subsection{Common-vacuum generalized map and mean occupation}
 \label{subsec:direct-generalized-number}
We use the input-to-output convention defined in Sec.~\ref{subsec:field-theoretic-admissibility}.
Let $a_R$ and $a_L$ annihilate the same reference vacuum, namely
$a_R|0_{\rm in}\rangle=a_L|0_{\rm in}\rangle=0$. For fermions, $a_L$ is the partner antiparticle annihilation operator. The right output operator $b_R(t,\omega)=\widetilde\alpha_\sigma(t,\omega)a_R+\widetilde\beta_\sigma(t,\omega)a_L^\dagger$ mixes the two input modes. In the input vacuum only the creation term contributes to the mean, giving $N_\sigma(t,\omega) =\langle0_{\mathrm{in}}|b_R^\dagger b_R|0_{\mathrm{in}}\rangle =|\widetilde\beta_\sigma(t,\omega)|^2$. Defining $q_\sigma=|\widetilde\beta_\sigma/\widetilde\alpha_\sigma|^2$, canonical normalization gives $N_\sigma=\frac{q_\sigma}{1-\sigma q_\sigma}$ or equivalently $q_\sigma=\frac{N_\sigma}{1+\sigma N_\sigma}$. Thus, $0\leq N_B<\infty$ and $0\leq N_F\leq1$. For fermions, $q_F$ exceeds unity when $N_F>1/2$ and diverges at $N_F=1$. However, the density matrix remains well defined in that limit. Substituting the exact bosonic coefficients~\eqref{eq:bosonic-alpha-recap} and~\eqref{eq:bosonic-beta-recap} yields the explicit generalized particle numbers,
\begin{equation}
    \begin{split}
        N_B\bigl(t\bigr)=
        \begin{cases}
        \dfrac{|g_B|^2}{\lambda_B^2}\sinh^2\bigl(\lambda_Bt\bigr),
        & |g_B|>|u_B|,\\[5pt]
        |g_B|^2t^2, & |g_B|=|u_B|,\\[5pt]
        \dfrac{|g_B|^2}{\Omega_B^2}\sin^2\bigl(\Omega_Bt\bigr),
        & |u_B|>|g_B|,
        \end{cases},
    \end{split}
    \label{eq:direct-number-regimes}
\end{equation}
where $\lambda_B^2=|g_B|^2-u_B^2$, $\Omega_B^2=u_B^2-|g_B|^2$, and each frequency is used only in its corresponding branch. Consequently, $N_B$ grows asymptotically as $e^{2\lambda_Bt}$ in the bosonic amplified regime, grows as $t^2$ in the critical regime, and oscillates in the stable bosonic regime. This oscillatory behavior provides a new mechanism for Krylov spreading localization \cite{Ma:2026ksc}, where $C_{K,B}=\vert{}\beta_k\vert{}^2$. Fermionic occupation is bounded by Pauli exclusion. However, this bound does not imply that the total particle number is conserved, since the Hamiltonian can create and annihilate pairs while conserving the number difference and parity.
 
 \subsection{Reduced spectra, modular gaps, and the Unruh-temperature criterion}
 \label{subsec:reduced-modular-unruh}
 
 We now extract the reduced spectra from the generalized coefficients of the pair Hamiltonian in Sec.~\ref{subsec:constant-generators}. Throughout this subsection, the two input annihilation operators act on the \emph{same} vacuum. For fermions, $a_L$ annihilates the partner antiparticle, and the labels $R,L$ denote the two members of the selected pair. These modes can be identified with physical Rindler modes only after the field-theoretic matching of Sec.~\ref{subsec:field-theoretic-admissibility}.
 
 \paragraph{Tracing the partner.}
 To see how the coefficients determine the density matrix, we invert the canonical transformation. The right input annihilation operator is $a_R=\widetilde\alpha_\sigma^*b_R-\widetilde\beta_\sigma b_L^\dagger$. With $z_\sigma\equiv\widetilde\beta_\sigma/\widetilde\alpha_\sigma^*$ and $q_\sigma\equiv\vert{}z_\sigma\vert{}^2$, the normalization yields,
\begin{equation}
    \begin{split}
        |0_{\mathrm{in}}\rangle_B=\sqrt{1-q_B}\sum_{n=0}^{\infty} z_B^n|n_R,n_L\rangle_b,\quad
        |0_{\mathrm{in}}\rangle_F=\frac{|0_R,0_L\rangle_b+z_F|1_R,1_L\rangle_b}
        {\sqrt{1+q_F}},
    \end{split}
    \label{eq:s42-schmidt-b}
\end{equation}
where $q_B=N_B/(1+N_B)$ fixes the geometric weights and $q_F=N_F/(1-N_F)$ gives the odds of occupying the fermionic pair. 
 As $N_F\to1$, the ratio $q_F$ diverges, but the normalization suppresses the vacuum component at the same rate. The normalized state approaches the occupied pair up to an overall phase. Tracing over the partner removes the relative phase, but preserves the occupation probabilities,
\begin{equation}
    \begin{split}
        \rho_R^B=\bigl(1-q_B\bigr)\sum_{n=0}^{\infty}
        \bigl(q_B\bigr)^n|n\rangle_b{}_b\langle n|,\quad
        \rho_R^F=\bigl(1-N_F\bigr)|0\rangle_b{}_b\langle0|
        +N_F|1\rangle_b{}_b\langle1|,
    \end{split}
    \label{eq:s42-reduced-b}
\end{equation}
with $\widehat n_R=b_R^\dagger b_R$ and $\operatorname{Tr}(\rho_R^\sigma\widehat n_R)=N_\sigma$. Thus, the generalized Bogoliubov coefficient controls the entire reduced spectrum of an isolated pure pair, not just its mean particle number.
 
 \paragraph{What the reduced spectrum fixes.}
 For $0<N_B<\infty$ and $0<N_F<1$, the spectra in \eqref{eq:s42-reduced-b} have successive probability ratios $q_\sigma$. Writing $\epsilon_\sigma=-\ln q_\sigma$ gives the normalized state $\rho_R^\sigma=Z_\sigma^{-1}e^{-\epsilon_\sigma\widehat n_R}$. Summing over the allowed occupations gives $Z_B=\bigl(1-e^{-\epsilon_B}\bigr)^{-1}$ for the infinite bosonic ladder and $Z_F=1+e^{-\epsilon_F}$ for the two fermionic levels. The dimensionless modular Hamiltonian $K_{R,\sigma}\equiv-\ln\rho_R^\sigma=\ln Z_\sigma+\epsilon_\sigma\widehat n_R$ therefore changes by $\epsilon_\sigma$ for each unit increase in occupation.

The bosonic gap $\epsilon_B=\ln\bigl(1+1/N_B\bigr)$ is positive because the geometric weights must decrease for the state to be normalizable. For fermions, $\epsilon_F=\ln\bigl[(1-N_F)/N_F\bigr]$ compares the probabilities of the empty and occupied states. Either probability can be larger, so the signed gap can pass through zero without spoiling normalization. These gaps characterize the reduced state. The pair Hamiltonian in \eqref{eq:unified-pair-H} couples the wedges for $g_\sigma\ne0$ and changes their individual occupations. If an independent field-theoretic construction specifies a positive right-wedge energy $\omega$ and its physical time-evolution generator, one may compare the single-mode spectrum with a Gibbs form and introduce the conditional spectral parameter $T_{\mathrm{spec},\sigma}(t,\omega) \equiv\frac{\omega}{\epsilon_\sigma(t,\omega)}$. Without that independent identification, this spectral parameter does not give a measured Unruh temperature. Once the matching condition in Sec.~\ref{subsec:field-theoretic-admissibility} is satisfied, this parameter can be regarded as a modified temperature, which we investigate in the following sections.
 
\begin{figure}[htbp]
 	\centering
 	\includegraphics[width=0.95\linewidth]
 	{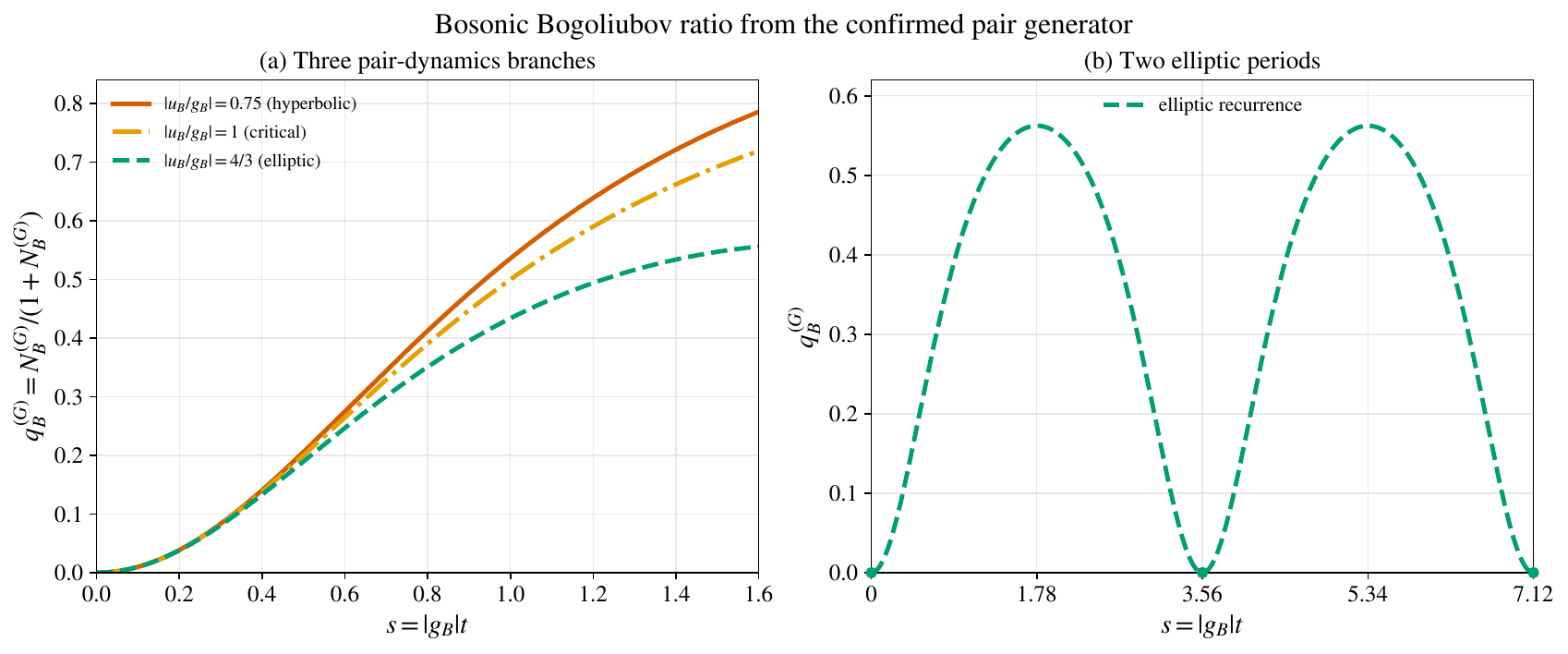}
 	\caption{Bosonic ratio $q_B=N_B/(1+N_B)$ versus $s=\vert{}g_B\vert{}t$. The three branches are plotted for $\vert{}u_B/g_B\vert{}=0.75,1,4/3$. The right panel shows two recurrences of the elliptic branch. The corresponding modular gap is $-\ln q_B$.}
 	\label{fig:s42-boson-ratio}
 \end{figure}

 \paragraph{Explicit bosonic and fermionic predictions.}
 For the constant generators already used in Sec.~\ref{subsec:direct-generalized-number}, the bosonic occupation \eqref{eq:direct-number-regimes} determines the gap through $\epsilon_B=-\ln q_B$. From the bosonic modular gap, $q_B$ approaches unity as $N_B$ goes to infinity, while the modular gap itself is determined by $q_B$. In particular, the modular gap vanishes as $N_B$ approaches infinity. Fig.~\ref{fig:s42-boson-ratio} shows the bosonic ratio in the three regimes. The most notable feature appears in the elliptic case, shown in the right panel of Fig.~\ref{fig:s42-boson-ratio}, which displays oscillatory behavior. In the hyperbolic regime, the occupation grows  exponentially, while $q_B$ approaches unity.  At the critical point, the occupation grows  quadratically with time. In the elliptic regime,  both the occupation and $q_B$ oscillate.
 
\begin{figure}[htbp]
 	\centering
 	\includegraphics[width=0.95\linewidth]
 	{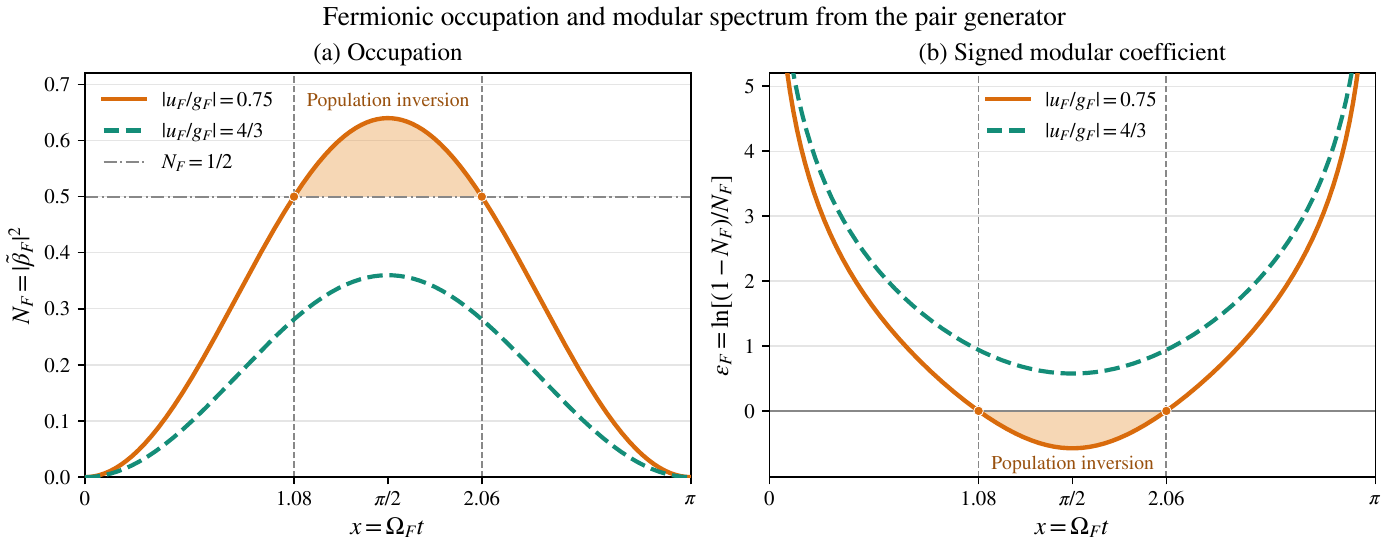}
 	\caption{Fermionic occupation and signed modular coefficient versus $x=\Omega_Ft$ for $\vert{}u_F/g_F\vert{}=0.75$ (orange) and $4/3$ (green). Their peak occupations are $0.64$ and $0.36$. The orange curve crosses $\epsilon_F=0$ at approximately $x=1.084$ and $2.057$; the reduced state stays regular there. At the pure-vacuum recurrences, the coefficient tends to $+\infty$. The shaded regions indicate population inversion, where \(N_F>1/2\) and \(\epsilon_F<0\).}
 	\label{fig:s42-fermion-gap}
 \end{figure}

 For fermions, substituting $N_F(t)=|g_F|^2\sin^2\bigl(\Omega_Ft\bigr)/\Omega_F^2$ into $\epsilon_F(t)=\ln\bigl[(1-N_F(t))/N_F(t)\bigr]$ relates the sign of the gap directly to the oscillating occupation. At $N_F=1/2$, one has $\rho_R^F=\mathbf1_2/2$ and $\epsilon_F=0$, indicating that the state is regular and maximally mixed. When $N_F>1/2$, the signed modular gap coefficient becomes negative, which indicates population inversion in this bounded two-level subsystem. However, this inversion occurs only in specific intervals, for which $|g_F|>|u_F|$ and $\sin^2(\Omega_Ft)> \frac{u_F^2+|g_F|^2}{2|g_F|^2}$. In particular, the signed spectral temperature becomes negative when the fermionic population is inverted. Here, we plot the occupation and the signed modular coefficient in Fig.~\ref{fig:s42-fermion-gap}. The left panel of Fig.~\ref{fig:s42-fermion-gap} clearly shows that the fermionic occupation is suppressed as the ratio $\vert{}u_F/g_F\vert{}$ increases. It also reaches the maximally mixed state at $\Omega_F t=1.08$ and $\Omega_F t=2.06$. In the right panel, the modular gap coefficient becomes negative between these two critical values, since it can be expressed in terms of the occupation.

\subsection{Spectral temperature at fixed Unruh calibration}
 \label{subsec:unruh_calibrated}
 
For acceleration $a>0$ and frequency $\omega>0$, let $\chi=2\pi\omega/a$, $T_U=a/(2\pi)$, and $z_U=e^{-\chi/2}$.
For bosons, we use $|g_B|t_B=r_U=\operatorname{artanh}z_U$ \cite{Ma:2026ksc}.
For fermions, we set $|g_F|t_F=\theta_U=\arctan z_U$.
At zero detuning, these choices give $N_B=\sinh^2 r_U$ and $N_F=\sin^2\theta_U$.
We keep these two model times fixed as we vary the detuning at a given $a$ and $\omega$.
For $\eta_B=u_B/|g_B|$, we obtain
\begin{equation}
    \begin{split}
        N_B\bigl(a,\omega;\eta_B\bigr)=
        \begin{cases}
        \displaystyle
        \frac{\sinh^2\!\biggl(r_U\sqrt{1-\eta_B^2}\biggr)}{1-\eta_B^2},
        & |\eta_B|<1,\\[6pt]
        r_U^2, & |\eta_B|=1,\\[4pt]
        \displaystyle
        \frac{\sin^2\!\biggl(r_U\sqrt{\eta_B^2-1}\biggr)}{\eta_B^2-1},
        & |\eta_B|>1.
        \end{cases},
    \end{split}
    \label{eq:bosonic_number_calibrated}
\end{equation}
where the threshold $|\eta_B|=1$ separates amplification from bounded oscillations. At fixed acceleration, $r_U$ sets the duration of the calibrated evolution in units of the inverse coupling. On the oscillatory branch, changing this duration can return the pair to the vacuum even at nonzero acceleration. Similarly, for $\eta_F=u_F/|g_F|$, the fermionic occupation is
\begin{equation}
    \begin{split}
        N_F\bigl(a,\omega;\eta_F\bigr)=|\tilde \beta_F|^2
        =\frac{\sin^2\!\biggl(\theta_U\sqrt{1+\eta_F^2}\biggr)}
        {1+\eta_F^2},
    \end{split}
    \label{eq:fermionic_number_calibrated}
\end{equation}
with the factor $\sqrt{1+\eta_F^2}$ arising from the compact $SU(2)$ generator. The bosonic SU(1,1) generator changes from hyperbolic to oscillatory behavior at $\vert{}\eta_B\vert{}=1$. These formulas contain the detuning directly in the Bogoliubov coefficients. Using the reduced spectra in \eqref{eq:s42-reduced-b}, the gaps $\epsilon_\sigma=-\ln q_\sigma$, and the definition of $T_{\mathrm{spec},\sigma}$, we obtain the spectral temperature for both
 bosonic and fermionic modes as
\begin{equation}
    \begin{split}
        \frac{T_{\mathrm{spec},\sigma}\bigl(a,\omega;\eta_\sigma\bigr)}{T_U\bigl(a\bigr)}
        =\frac{\chi\bigl(a,\omega\bigr)}
        {\ln\!\biggl[\bigl(1+\sigma N_\sigma\bigr)/N_\sigma\biggr]},
    \end{split}
    \label{eq:temperature_ratio_calibrated}
\end{equation}
where $N_B$ and $N_F$ are given in Eqs.~\eqref{eq:bosonic_number_calibrated} and~\eqref{eq:fermionic_number_calibrated}.
The model times need not coincide with the observer's proper time.
We write $s_B=|g_B|t_B=r_U$ and $s_F=|g_F|t_F=\theta_U$.
For finite $a,\omega>0$ and real $\eta_\sigma=u_\sigma/|g_\sigma|$,
Eqs.~\eqref{eq:bosonic_number_calibrated} and \eqref{eq:fermionic_number_calibrated} imply
\begin{equation}
0\leq N_\sigma(a,\omega;\eta_\sigma)
\leq N_{U,\sigma}
=\frac{1}{e^{2\pi\omega/a}-\sigma}.
\label{eq:occupation_bound}
\end{equation}
The upper equality holds only at zero detuning. For bosons with $|\eta_B|<1$, we define $k=\sqrt{1-\eta_B^2}$. Since $\sinh x/x$ increases for $x>0$, we obtain $\sinh(kr_U)/k\leq\sinh r_U$.
At and above the threshold, the amplitude is bounded by $r_U<\sinh r_U$, since $|\sin x|\leq |x|$. For fermions, we define $k=\sqrt{1+\eta_F^2}$ and $\theta=\theta_U\in(0,\pi/4)$.
If $k\theta\leq\pi/2$, the decrease of $\sin x/x$ on this interval gives $|\sin(k\theta)|/k\leq\sin\theta$.
If $k\theta>\pi/2$, we have $|\sin(k\theta)|/k\leq 1/k <2\theta/\pi<\sin\theta$. This proves Eq.~\eqref{eq:occupation_bound} on every oscillatory branch. Since $q_\sigma=N_\sigma/(1+\sigma N_\sigma)$
increases with $N_\sigma$, we obtain
\begin{equation}
q_\sigma\leq e^{-2\pi\omega/a},
\qquad
\epsilon_\sigma\geq\frac{2\pi\omega}{a},
\qquad
0\leq T_{\mathrm{spec},\sigma}\leq T_U.
\label{eq:spectral_temperature_bound}
\end{equation}
At a vacuum recurrence, the spectral temperature
is defined by continuity.

\begin{figure}[tbp]
 	\centering
 	\includegraphics[width=\linewidth]{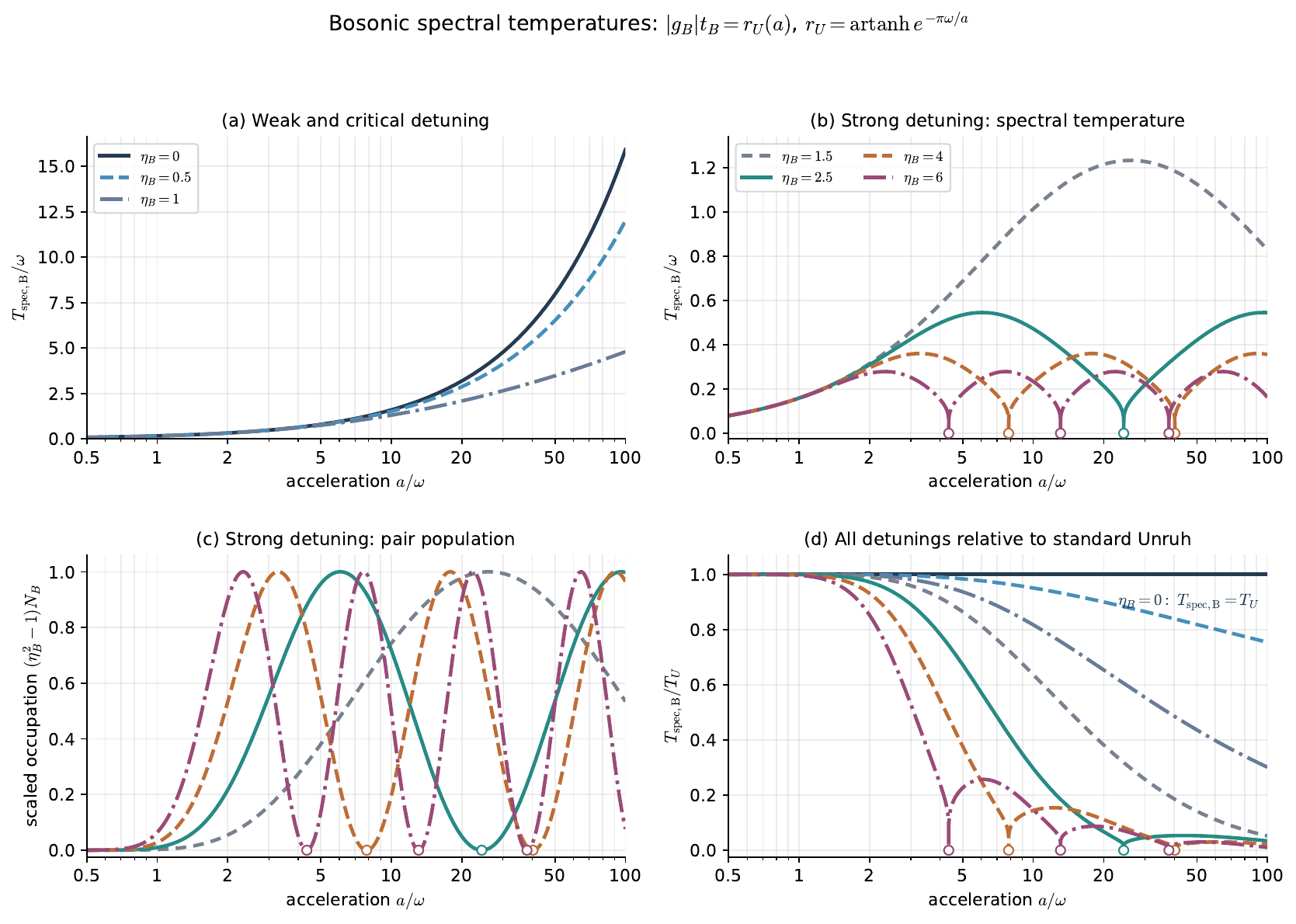}
 	\caption{Bosonic spectra across weak, critical, and oscillatory detuning regimes, computed from the direct generalized SU(1,1) map using $\vert{}g_B\vert{}t_B=r_U(a,\omega)$ and $\eta_B=u_B/\vert{}g_B\vert{}$. All horizontal axes show $a/\omega$ on a logarithmic scale. Panel (a) displays $T_{\mathrm{spec},B}/\omega$ for $\eta_B=0,0.5,1$, including the Unruh reference and critical detuning. Panel (b) shows the spectral temperature for $\eta_B=1.5,2.5,4,6$ on a separate vertical scale. Panel (c) shows the scaled strong-detuning occupation $(\eta_B^2-1)N_B=\sin^2(\kappa_Br_U)$. The physical occupation is obtained by dividing each curve by $\eta_B^2-1$. Panel (d) compares all indicated detunings using $T_{\mathrm{spec},B}/T_U$, with the same colors and line styles as in panels (a)--(c). Open circles mark zeros of $\beta_B$. The $\eta_B=0$ curve coincides with the standard Unruh result at every acceleration. This temperature is a one-mode spectral parameter.}
 	\label{fig:unruh_calibrated_boson}
 \end{figure}

\begin{figure}[tbp]
 	\centering
 	\includegraphics[width=\linewidth]{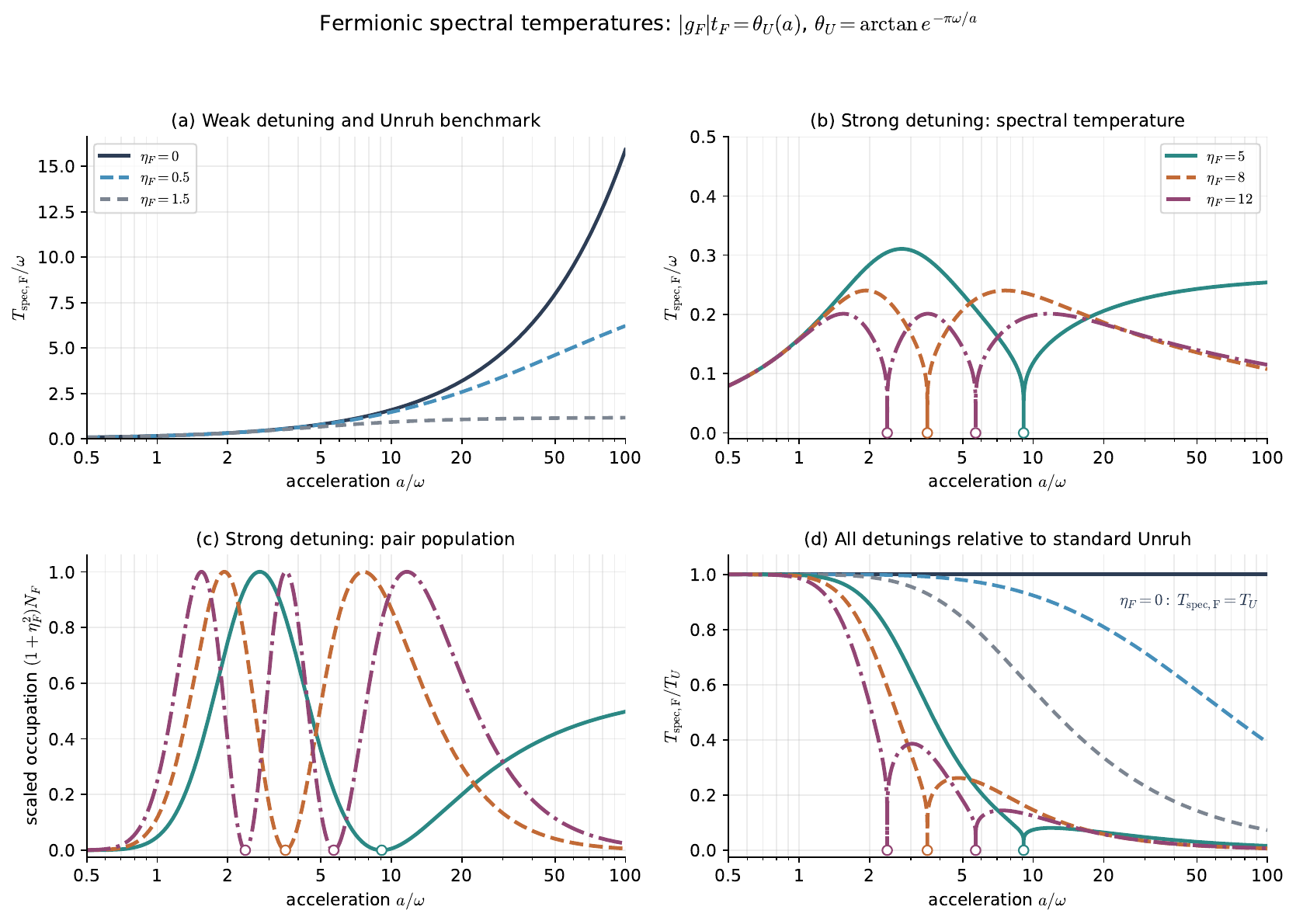}
 	\caption{Fermionic spectra across small and strong detuning regimes from the direct SU(2) Bogoliubov map, using $\vert{}g_F\vert{}t_F=\theta_U(a,\omega)$ and $\eta_F=u_F/\vert{}g_F\vert{}$. All horizontal axes show $a/\omega$ on a logarithmic scale. Panel (a) displays $T_{\mathrm{spec},F}/\omega$ for $\eta_F=0,0.5,1.5$, including the standard Unruh reference. Panel (b) shows the oscillatory spectral temperature for $\eta_F=5,8,12$ on a separate vertical scale. Panel (c) shows the scaled occupation $(1+\eta_F^2)N_F=\sin^2(\kappa_F\theta_U)$. Dividing each curve by $1+\eta_F^2$ recovers the physical occupation. Panel (d) compares all indicated detunings using $T_{\mathrm{spec},F}/T_U$, with matching colors and line styles. Open circles mark zeros of $\beta_F$, where $N_F=T_{\mathrm{spec},F}=0$. The $\eta_F=0$ curve recovers $T_{\mathrm{spec},F}/T_U=1$ for every acceleration.}
 	\label{fig:unruh_calibrated_fermion}
 \end{figure}

The bosonic spectral temperature is plotted in Fig.~\ref{fig:unruh_calibrated_boson}(a), where the zero-detuning curve reproduces $T_U$ directly. At fixed $\omega$ and large $a/\omega$, the temperature scales as $a^{\sqrt{1-\eta_B^2}}$ for $\vert{}\eta_B\vert{}<1$ and as $\ln^2(a/\omega)$ at the threshold $\vert{}\eta_B\vert{}=1$, whereas for $\vert{}\eta_B\vert{}>1$ it stays bounded and oscillates [panel~(b)]. Its zeros match those of the occupation number shown in panel~(c), and panel~(d) confirms that all detuned curves remain below $T_U$, in line with Eq.~\eqref{eq:spectral_temperature_bound}. Turning to fermions, the unrestricted evolution of Fig.~\ref{fig:s42-fermion-gap} can reach $N_F>1/2$, while the calibrated curves in Fig.~\ref{fig:unruh_calibrated_fermion} stay strictly below $1/2$. Because the angle satisfies $0<k\theta_U<k\pi/4$ with $k=\sqrt{1+\eta_F^2}$, the first interior maximum appears only for $\vert{}\eta_F\vert{}>\sqrt{3}$, and the first nonzero return to the vacuum requires $\vert{}\eta_F\vert{}>\sqrt{15}$. Those vacuum returns produce the zeros seen in panels~(b)--(d).

  We next examine whether all frequencies can share a common temperature. Suppose that the spectrum extends to arbitrarily
high frequencies at fixed $a$ and the detuning remains bounded in this limit. With $q_U=e^{-2\pi\omega/a}$, the calibrations give $s_\sigma=\sqrt{q_U}+\sigma q_U^{3/2}/3
+O(q_U^{5/2})$. Expanding the occupation numbers yields
\begin{equation}
N_\sigma=q_U+
\left(\sigma-\frac{\eta_\sigma^2}{3}\right)q_U^2
+O(q_U^3).
\label{eq:high_frequency_occupation}
\end{equation}
Consequently, we obtain
\begin{equation}
\begin{split}
q_\sigma&=q_U-\frac{\eta_\sigma^2}{3}q_U^2
+O(q_U^3),\\
\epsilon_\sigma&=\frac{2\pi\omega}{a}
+\frac{\eta_\sigma^2}{3}q_U
+O(q_U^2).
\end{split}
\label{eq:high_frequency_modular_gap}
\end{equation}
Thus, $\epsilon_\sigma/\omega\to 2\pi/a$. A common Gibbs temperature for the prescribed mode energies at zero chemical potential must equal $T_U$. Strict suppression at any included
mode with nonzero detuning excludes this possibility. A detector response requires the field correlation function along a specified trajectory \cite{Letaw:1980yv,Louko:2007mu,Barbado:2012fy}.
Studies of accelerated Unruh--DeWitt detectors examine how motion affects their shared entanglement \cite{Li:2025bzd}.
Field correlations also enter calculations of correlation harvesting near a BTZ black hole \cite{Liu:2025bpp}.

\section{Krylov complexity and the Fubini--Study metric}
\label{krylov complexity and fisher metric}

We now compare the geometry of the pure pair states with the spread of the evolving vacuum in the Lanczos basis.
The Fubini--Study metric measures the local distinguishability of pure states \cite{Provost:1980nc,Braunstein:1994zz}.
A bosonic Gaussian state is determined by its first moments and covariance matrix. These data also determine the fidelity between two such states \cite{Weedbrook:2011wxo,Banchi:2015rmr}.
For the reduced fermionic mode, the corresponding question concerns the geometry of a mixed two-level state \cite{Ercolessi:2012vwt}.
Here we use the pure state of the pair because it retains the relative phase lost in the partial trace.

\subsection{Fubini--Study geometry of the detuned pair states}
\label{subsec:fs_unruh_detuning}
To obtain the Fubini--Study metric, we take $t$ and $\eta_\sigma$ as independent parameters. We use the Schr\"odinger state
$|\Psi_\sigma(t)\rangle=U_\sigma(t)|0_{\rm in}\rangle$
in a fixed occupation basis. The Bogoliubov coefficients are defined by $U_\sigma^\dagger\Xi_\sigma U_\sigma
=S_\sigma^{\rm gen}\Xi_\sigma$. The inverse transformation gives
 $\left(\widetilde\alpha_\sigma^*a_R -\widetilde\beta_\sigma a_L^\dagger\right)|\Psi_\sigma(t)\rangle=0$. The normalized amplitudes are those of Eq.~\eqref{eq:s42-schmidt-b}, expressed in the fixed input occupation basis. From these wave
functions, the Fubini--Study metric is defined as
\begin{equation}
    \begin{split}
        g^{\mathrm{FS}}_{ij}
        =\operatorname{Re}\!\biggl[
        \langle\partial_i\Psi|\partial_j\Psi\rangle
        -\langle\partial_i\Psi|\Psi\rangle
        \langle\Psi|\partial_j\Psi\rangle\biggr],
        \qquad ds_{\mathrm{FS}}^2=g^{\mathrm{FS}}_{ij}dx^i dx^j,
    \end{split}
    \label{eq:fs_definition_pairs}
\end{equation}
where the subtraction removes the component parallel to the state, ensuring that a global phase contributes no distance. A change of relative phase between distinct pair sectors survives this projection. The metric can therefore distinguish two pure states whose reduced occupation probabilities agree. To separate changes in probabilities from changes in relative phase, we write $|\Psi\bigl(N,\varphi\bigr)\rangle =\sum_n\sqrt{p_n\bigl(N\bigr)}\,e^{in\varphi}|n_R,n_L\rangle$, with $\sum_n p_n=1$, $\sum_n n p_n=N$, and $\langle m_R,m_L\vert{}n_R,n_L\rangle=\delta_{mn}$. One straightforwardly obtains $\partial_N\vert{}\Psi\rangle=\sum_n\frac{\partial_Np_n}{2\sqrt{p_n}}\,e^{in\varphi}\vert{}n,n\rangle$ and $\partial_\varphi\vert{}\Psi\rangle=i\sum_n n\sqrt{p_n}\,e^{in\varphi}\vert{}n,n\rangle$. Normalization gives $\langle\Psi|\partial_N\Psi\rangle=0$, while $\langle\Psi|\partial_\varphi\Psi\rangle=iN$. The squared norms of the two derivatives are $\frac14\sum_n(\partial_N p_n)^2/p_n$ and $\langle n^2\rangle$, respectively. For the off-diagonal element, we also have $\langle\partial_N\Psi\vert{}\partial_\varphi\Psi\rangle=\frac{i}{2}\sum_n n\,\partial_Np_n=\frac{i}{2}\partial_N\langle n\rangle=\frac{i}{2}$. Since only the real part enters the Fubini--Study metric, this purely imaginary term does not contribute. Combining these results, we obtain the universal Fubini--Study metric for these two cases,
\begin{equation}
    \begin{split}
        ds^2=
        \frac14\sum_n\frac{\bigl(\partial_Np_n\bigr)^2}{p_n}\,dN^2
        +\operatorname{Var}\bigl(n\bigr)\,d\varphi^2,
    \end{split}
    \label{universal metric}
\end{equation}
in which the first term measures changes in the probability distribution and the variance sets the sensitivity to relative phase. For a state supported on a single pair number, the phase factor multiplies the entire state and the variance vanishes. A spread over several pair numbers makes the same phase change observable through interference. For bosonic and fermionic cases, we have $\operatorname{Var}_B(n)=N_B(1+N_B),\qquad
\operatorname{Var}_F(n)=N_F(1-N_F)$. Using $N_\sigma$ and $\varphi_\sigma$ as independent coordinates, the probability term in \eqref{eq:fs_definition_pairs} gives the radial contribution $dN_\sigma^2/[4N_\sigma(1+\sigma N_\sigma)]$. The phase contribution is $N_\sigma(1+\sigma N_\sigma)\,d\varphi_\sigma^2$. At equal mean occupation, the bosonic distribution has the larger variance and hence the greater sensitivity to a small change of phase. With $N_B=\sinh^2r$ and $N_F=\sin^2\vartheta$, these two metrics become $ds_B^2=dr^2+\frac{\sinh^2(2r)}{4}d\varphi_B^2$ and $ds_F^2=d\vartheta^2+\frac{\sin^2(2\vartheta)}{4}d\varphi_F^2$. Here, we calculate their Ricci scalars to analyze the geometric properties of these two generalized Bogoliubov transformations. For these two metrics, a direct calculation gives Ricci scalars of $-8$ and $+8$ for the bosonic and fermionic cases, respectively. Thus, the detuning parameters do not alter the underlying geometry, which we discuss in detail in the next sections. To pull back the metric to the model parameters, we introduce $x^i=(s_\sigma,\eta_\sigma)$, where $s_\sigma=|g_\sigma|t$ and $\eta_\sigma=u_\sigma/|g_\sigma|$. Using $\sigma=+1$ for bosons and $\sigma=-1$ for fermions, we obtain
\begin{equation}
    \begin{split}
        g^{\bigl(\sigma\bigr)}_{ij}
        =\frac{\partial_iN_\sigma\,\partial_jN_\sigma}
        {4N_\sigma\bigl(1+\sigma N_\sigma\bigr)}
        +N_\sigma\bigl(1+\sigma N_\sigma\bigr)
        \partial_i\varphi_\sigma
        \partial_j\varphi_\sigma,
    \end{split}
    \label{eq:fs_general_pullback}
\end{equation}
where $N_B$ and $N_F$ follow from the generalized Bogoliubov coefficients in Eqs.~\eqref{eq:bosonic_number_calibrated} and~\eqref{eq:fermionic_number_calibrated}, while $\varphi_\sigma$ is determined by their complex amplitude ratios. For a variation of the detuning at fixed interaction time, the first term measures the change in the occupation probabilities. Even at a stationary point of the occupation, the second term can give a nonzero distance if the relative phase varies and the occupation variance is finite and nonzero. Next, we examine the relation between Krylov complexity and the corresponding Fubini--Study metric.

\subsection{Fubini--Study volume and pair Krylov complexity}
\label{subsec:fs_volume_krylov}
Since each pair-state manifold is two-dimensional, its Fubini--Study volume is an area. Throughout this subsection, $\varphi_\sigma$ denotes the physical relative phase of the pair amplitudes and has period $2\pi$. The bosonic and fermionic occupations satisfy $0\leq N_B<\infty$ and $0\leq N_F\leq1$, respectively. In the intrinsic coordinates $(N_\sigma,\varphi_\sigma)$, the metric in \eqref{eq:fs_general_pullback} is diagonal. Writing $v_\sigma=N_\sigma(1+\sigma N_\sigma)$ for the occupation variance gives $g_{NN}=1/(4v_\sigma)$ and $g_{\varphi\varphi}=v_\sigma$. A larger variance increases the distance associated with a phase change and decreases the distance associated with a given change in the mean. The two factors cancel in the determinant, $\det g^{(\sigma)}=1/4$, leaving the same area element $d\mathcal V_\sigma=\tfrac12\,dN_\sigma\,d\varphi_\sigma$ for both statistics.

Integrating from the vacuum to $N_\sigma$ over a full phase period gives $\mathcal V_\sigma(N_\sigma)=\pi N_\sigma$. This area covers a disk for bosons and a spherical cap for fermions. The integration includes every relative phase at each intermediate occupation, even when the actual evolution follows only one curve through those states.
This area relation does not make Krylov complexity a distance between arbitrary states \cite{Aguilar-Gutierrez:2023nyk}.
For $\eta_\sigma=0$, the bosonic number density is $N_B=\sinh^2(r)$ with $r=|g_B| t$, and the fermionic number density is $N_F=\sin^2(\vartheta)$ with $\vartheta=|g_F|t$. The full fermionic $\mathrm{SU}(2)$ pair-state sphere has area $\pi$, whereas the bosonic $\mathrm{SU}(1,1)$ disk has unbounded area. Acting on the pair vacuum, the Hamiltonian links only adjacent pair-number states. For $g_\sigma\ne0$, the phase of the coupling can be absorbed into the basis states. The diagonal Lanczos coefficient $a_n^{(\sigma)}=2u_\sigma\bigl(n+\sigma/2\bigr)$ gives the energy of the $n$th pair state. The hopping coefficient $b_{n+1}^{(\sigma)}=|g_\sigma|\sqrt{(n+1)(1+\sigma n)}$ determines the transition amplitude to the next state. The fermionic ladder terminates at $b_2^{(-)}=0$. The Lanczos basis thus agrees with the pair basis up to phases. The mean Lanczos index defines the complexity $C_{K,\sigma}=\sum_n nP_n^{(\sigma)}$, where $P_n=|\phi_n|^2$. From the pair states in~\eqref{eq:s42-schmidt-b}, we explicitly have $P_n^{(B)}=(1-q_B)q_B^n$, $P_0^F=1-N_F$ and $P_1^F=N_F$. For bosons, the first moment of the geometric distribution gives $C_{K,B}=q_B/(1-q_B)=N_B$. For fermions, only the occupied state contributes to the first moment, so $C_{K,F}=P_1^{(F)}=N_F$. The area found above therefore satisfies $\mathcal V_\sigma(N_\sigma)=\pi C_{K,\sigma}=\pi|\widetilde\beta_\sigma|^2$. The factor $\pi$ combines the area density $1/2$ with the phase period $2\pi$. This agrees with~\cite{Caputa:2021sib,Zhai:2024tkz}.
This argument uses one Lanczos vector for each allowed pair number.
With several channels, different configurations can have the same total pair number \cite{Ma:2026ksc}.
We next show how the relative phase of a single pair affects the complexity of a product of two pairs.

 \subsection{Equal occupations and phase-sensitive distinctions}
 \label{subsec:equal-occ-phase}
 
To compare two states with equal occupation, we take two Hamiltonians sharing the same coupling $g_\sigma$ but opposite detunings $u_\sigma$ and $-u_\sigma$, whose Bogoliubov coefficients obey $\widetilde{\alpha}_\sigma(-u_\sigma)=\widetilde{\alpha}_\sigma^*(u_\sigma)$ and $\widetilde{\beta}_\sigma(-u_\sigma)=\widetilde{\beta}_\sigma(u_\sigma)$. Even though the mean occupations match, the relative phases between pair amplitudes can still differ. Whenever the pair amplitude is nonzero, we define this phase by $\varphi_\sigma=\arg\!\bigl(\frac{\tilde\beta_\sigma}{\tilde\alpha_\sigma^*}\bigr)$, so that the $n$-pair amplitude carries a factor $e^{in\varphi_\sigma}$. Once the left mode is traced out, cross terms between different pair numbers vanish by $\langle m_L\vert{}n_L\rangle=\delta_{mn}$, leaving identical right-mode density matrices. As a result, all measurements restricted to the right mode yield the same statistics in both evolutions; in particular, they share the same entanglement entropy and, wherever defined, the same spectral temperature at a given physical mode energy $\omega$. Distinguishing the two states therefore requires a phase-sensitive operator. Let us define $G_-^{(+)}=b_L b_R$ for bosons and $G_-^{(-)}=d_L c_R$ for fermions, together with $G_+^{(\sigma)}=(G_-^{(\sigma)})^\dagger$. Writing $c_n$ for the $n$-pair amplitude, we have $\langle G_-^{(+)}\rangle=\sum_{n\geq1}n\,c_{n-1}^*c_n$ for bosons and $\langle G_-^{(-)}\rangle=c_0^*c_1$ for fermions. Both quantities probe adjacent pair-number amplitudes and evaluate to $\langle G_-^{\bigl(\sigma\bigr)}\rangle=\tilde\alpha_\sigma\tilde\beta_\sigma=\sqrt{N_\sigma\bigl(1+\sigma N_\sigma\bigr)}\,e^{i\varphi_\sigma}$, where the magnitude depends only on the mean occupation while the phase records the coherence between neighboring pair states. Using the coupling as a natural phase reference, we introduce the Hermitian observable $X_\sigma=\frac{g_\sigma G_+^{(\sigma)}+g_\sigma^*G_-^{(\sigma)}}{2\vert{}g_\sigma\vert{}}$, so that $2\vert{}g_\sigma\vert{}X_\sigma$ is simply the pair creation and annihilation term of the Hamiltonian and vanishes in the vacuum.

Since each created pair shifts $G_0^{(\sigma)}$ by unity, the change relative to the initial vacuum (denoted by $\Delta$) satisfies $\Delta\langle G_0^{(\sigma)}\rangle=N_\sigma$. Conservation of the time-independent Hamiltonian then gives $\Delta\langle H_\sigma\rangle=2u_\sigma N_\sigma+2\vert{}g_\sigma\vert{}\langle X_\sigma\rangle=0$, so the quadrature obeys $\langle X_\sigma\rangle=-u_\sigma N_\sigma/\vert{}g_\sigma\vert{}$. Unlike the occupation number, this expectation value remembers the sign of the detuning: flipping $u_\sigma \to -u_\sigma$ keeps the particle counts fixed but reverses the sign of $\langle X_\sigma\rangle$ whenever pairs are produced, as the shift in the pair-coupling term balances the change in diagonal energy. Note, however, that when the two modes lie in opposite Rindler wedges, $X_\sigma$ is a joint operator inaccessible to a right-wedge observer alone. As a concrete example, choose $g_F>0$, $u_F=\pm2g_F$, and $t=\pi/(2\sqrt{5}\,g_F)$, so that $\Omega_F t=\pi/2$. Up to overall phases, the resulting fermionic pair states are $\vert{}\Psi_{F,\pm}\rangle=\frac{2\vert{}0_R0_L\rangle\mp\vert{}1_R1_L\rangle}{\sqrt{5}}$. Both cases yield the same right-mode occupation probability of $1/5$ and the same spectral temperature $T_{\mathrm{spec},F}=\omega/\ln 4$, yet their quadrature values have opposite signs: $\langle X_F\rangle_{+u}=-2/5$ and $\langle X_F\rangle_{-u}=+2/5$. The two states differ only in the relative sign between the vacuum and one-pair amplitudes, which any local number measurement erases.
 
The same distinction shows up in the joint-state fidelity. Given two states with identical pair-number probabilities $p_n$ but a relative phase shift $\Delta\varphi$, their overlap reads $\sum_n p_n e^{in\Delta\varphi}$. Evaluating this sum for the bosonic geometric distribution and the fermionic two-level distribution yields the squared fidelities
\begin{equation}
    \begin{split}
        \mathcal F_B=\frac{1}{1+4N_B\bigl(1+N_B\bigr)\sin^2\bigl(\Delta\varphi/2\bigr)},\quad
        \mathcal F_F=1-4N_F\bigl(1-N_F\bigr)\sin^2\bigl(\Delta\varphi/2\bigr),
    \end{split}
    \label{eq:equal-occ-fidelity}
\end{equation}
where $\Delta\varphi$ is the phase difference at fixed occupation. At $N_F=1/2$, for instance, a phase shift of $\pi$ makes the two fermionic states orthogonal, even though their right-wedge density matrices stay the same once the partner mode is traced out. Hence, the fidelity separates states that share the same Krylov complexity. To write this overlap in terms of detuning and mean occupation, we pick a common phase convention with $g_\sigma>0$ and set $\eta_\sigma=u_\sigma/g_\sigma$. For opposite detunings, the Bogoliubov coefficients take the form $\widetilde{\alpha}_{\sigma,\pm}=c_\sigma\mp i\eta_\sigma f_\sigma$ and $\widetilde{\beta}_\sigma=-if_\sigma$, where $c_\sigma$ and $f_\sigma$ are real functions satisfying $N_\sigma=f_\sigma^2$. This gives the pair correlators $\langle G_-^{(\sigma)}\rangle_\pm=\mp\eta_\sigma N_\sigma-ic_\sigma f_\sigma$, which share the same magnitude but generally carry different phases. It follows that
\begin{equation}
\begin{split}
&\left|
\langle G_-^{(\sigma)}\rangle_+
-\langle G_-^{(\sigma)}\rangle_-
\right|^2\\
&=4N_\sigma(1+\sigma N_\sigma)
\sin^2(\Delta\varphi_\sigma/2)
=4\eta_\sigma^2N_\sigma^2.
\end{split}
\end{equation}
Substituting this relation into
Eq.~\eqref{eq:equal-occ-fidelity}, we obtain $\mathcal F_B=
\frac{1}{1+4\eta_B^2N_B^2}$ and $\mathcal F_F=1-4\eta_F^2N_F^2$. 

\subsection{Excess Krylov complexity from opposite detunings}
\label{subsec:excess_krylov_complexity}

A Krylov basis depends on both the generator and the initial state \cite{Balasubramanian:2025xkj}. Prior work has extended this idea to density-matrix evolution \cite{Caputa:2024vrn}, symmetry-resolved spreading \cite{Caputa:2025ozd}, and multiple initial vectors \cite{Craps:2024suj}. Here, we keep a single product vacuum and flip the generator in just one channel. Take two independent channels with the same real coupling $g=g_\sigma>0$ and detuning magnitude $\vert{}u\vert{}=\vert{}u_\sigma\vert{}$. Let $H(\pm u)$ be their single-pair Hamiltonians, evolving the vacuum to $\vert{}\psi_\pm(t)\rangle=e^{-itH(\pm u)}\vert{}0\rangle$ with squared overlap $\mathcal F_\sigma=\vert{}\langle\psi_+\vert{}\psi_-\rangle\vert{}^2$. We compare two composite Hamiltonians, $H_{++}=H(u)\otimes I+I\otimes H(u)$ and $H_{+-}=H(u)\otimes I+I\otimes H(-u)$, each building its own Lanczos basis from the product vacuum. Because both detuning signs yield the same occupation $N$, their right-mode reduced states match at all times: $\rho_R^{++}(t)=\rho_R^{+-}(t)=\rho_R(N)^{\otimes 2}$. Under $H_{++}$, the summed pair generators act as a single ladder, so the Lanczos index equals the total pair number and $C_{++}=2N$. For the opposite-detuning case $H_{+-}$, we obtain instead
\begin{equation}
C_{+-}-C_{++}
\geq\frac{1-\mathcal F_\sigma}{2}.
\label{eq:excess_complexity_bound}
\end{equation}
Define $P_{\le n}$ as the projector onto states with at most $n$ pairs, and $Q_{\le n}$ as the projector onto the span of $\{H_{+-}^j\vert{}00\rangle\}_{0\le j\le n}$. Since each action of $H_{+-}$ creates at most one pair, we have $Q_{\le n}\le P_{\le n}$. Assuming $C_{+-}$ is finite for the evolved state inside the closed Krylov subspace, we can write both means as sums of tail probabilities. This gives $C_{+-}-\langle\hat n\rangle=\sum_{n=0}^{\infty}\langle P_{\le n}-Q_{\le n}\rangle$, where $\hat n$ is the total pair-number operator for the two channels.

Introduce the swap operator $\mathsf W$ that exchanges the two pair spaces (noting that for fermions, each space carries even parity). In $H_{+-}^n\vert{}00\rangle$, only the raising terms can generate $n$ pairs, yielding a contribution proportional to $(G_{+,1}+G_{+,2})^n\vert{}00\rangle$ that is symmetric under $\mathsf W$. Consequently, every antisymmetric $n$-pair state falls inside the range of $P_{\le n}-Q_{\le n}$, and summing the weights of these antisymmetric states over $n$ leads to
\begin{equation}
 C_{+-}-\langle\hat n\rangle
 \geq \left\langle\frac{I-\mathsf W}{2}\right\rangle
 =\frac{1-\mathcal F_\sigma}{2}.
\end{equation}
In the product state $\vert{}\psi_+\rangle\otimes\vert{}\psi_-\rangle$, the swap expectation value evaluates to $\langle\mathsf W\rangle=\vert{}\langle\psi_+\vert{}\psi_-\rangle\vert{}^2$, which gives the last equality. Combining this with $\langle\hat n\rangle=2N=C_{++}$ establishes Eq.~\eqref{eq:excess_complexity_bound}. While superadditivity under product dynamics was previously shown in Ref.~\cite{Murugan:2026wss}, our result bounds the excess complexity directly from below in terms of the single-pair overlap.

\subsubsection{Two fermionic pairs}
\label{subsubsec:two_fermionic_pairs}

\begin{figure}[htbp]
 \centering
 \includegraphics[width=0.98\linewidth]{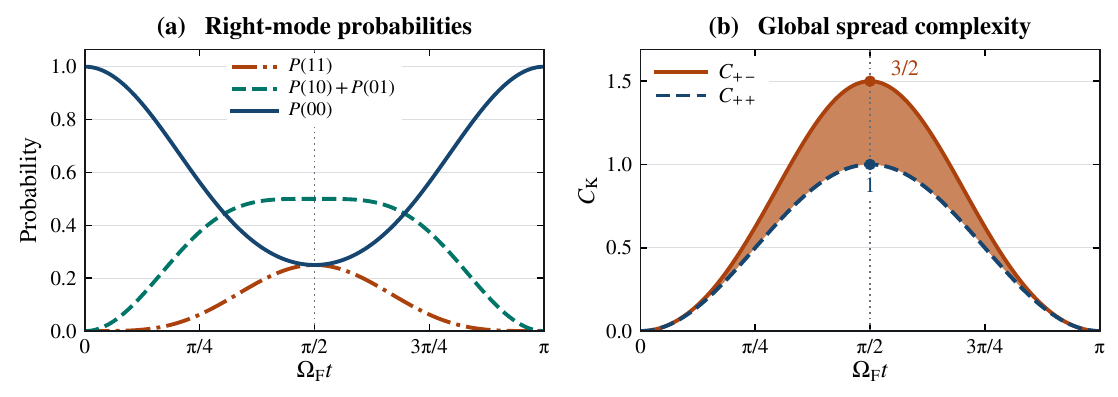}
 \caption{Two fermionic pairs at $u=g$ under unrestricted time evolution.
 (a) The dashed curve gives the sum of the two equal probabilities
 $P(10)$ and $P(01)$. (b) The shaded gap between $C_{+-}$ (solid)
 and $C_{++}$ (dashed) is the antisymmetric probability
 $\tfrac12\sin^4(\Omega_F t)$.}
 \label{fig:two_fermionic_pairs}
\end{figure}

In the fermionic case, $\vert{}0\rangle$ and $\vert{}1\rangle$ stand for the vacuum and occupied-pair states in each channel. Starting from $\vert{}00\rangle$, both Lanczos chains share the same first vector, $(\vert{}10\rangle+\vert{}01\rangle)/\sqrt{2}$, before terminating at index two. There, $H_{++}$ reaches $\vert{}11\rangle$, whereas $H_{+-}$ produces a state proportional to $2u\vert{}A\rangle+\sqrt{2}g\vert{}11\rangle$ with $\vert{}A\rangle=(\vert{}10\rangle-\vert{}01\rangle)/\sqrt{2}$. Because $\vert{}A\rangle$ contains only one pair yet sits at Lanczos index two, its weight accounts for the entire complexity excess,
\begin{equation}
 C_{+-}-C_{++}
 =|\langle A|\bigl(|\psi_+\rangle\otimes|\psi_-\rangle\bigr)|^2
 =\frac{1-\mathcal F_F}{2}
 =2\eta_F^2 N_F^2 .
 \label{eq:fermionic_exact_excess}
\end{equation}
Setting $u=g$, we see from Fig.~\ref{fig:two_fermionic_pairs}(a) that both detuning choices yield the exact same right-mode probabilities over the full cycle. At $\Omega_F t=\pi/2$, all four outcomes occur with equal probability, so both reduced states become $I_4/4$; even so, panel~(b) shows that $C_{++}=1$ while $C_{+-}=3/2$. This gap remains after imposing the Unruh calibration: at $u=g$ and $\theta_U=\pi/(4\sqrt{2})$, we get $N_F=1/4$, which gives $C_{++}=1/2$ versus $C_{+-}=5/8$.

\section{The Boltzmann approximation and the collective Poisson limit}
 \label{sec:ucl_classical_limit}
For bosonic pairs, we need to separate two distinct limits. In the Boltzmann approximation, one simply keeps the leading term of each individual mode occupation. In the collective limit, by contrast, the number of weakly occupied channels grows while the total mean occupation stays finite—and it is only this second limit that yields the contraction to the Heisenberg--Weyl (HW) algebra below.

\subsection{The Boltzmann approximation for a single channel}
 \label{subsec:ucl_thermodynamics}
Consider independent bosonic pairs and write $q_j=\vert{}\widetilde\beta_{B,j}/\widetilde\alpha_{B,j}^*\vert{}^2$. From the geometric weights, the partition function reads $\Xi_{\mathrm B}=\prod_j(1-q_j)^{-1}$, so that $\ln\Xi_{\mathrm B}=\sum_j\sum_{\ell=1}^{\infty}q_j^\ell/\ell$ and the mean occupation is $N_j=q_j\,\partial_{q_j}\ln\Xi_{\mathrm B}=q_j/(1-q_j)$. Retaining only the $\ell=1$ term yields the Maxwell--Boltzmann (MB) approximation, $\Xi_{\mathrm{MB}}=\exp(\sum_j q_j)$ and $N_{j,\mathrm{MB}}=q_j$ \cite{heissenberg2022classical}, with an exact relative error $(N_j-q_j)/N_j=q_j$ whenever $N_j>0$. Note that a small $q_j$ need not signal thermality—it can equally arise from coherent dynamics. On the oscillatory branch $\vert{}\eta_B\vert{}>1$, for example, $q_B(t)\le 1/\eta_B^2$, meaning that $\vert{}u_B\vert{}\ge 10\vert{}g_B\vert{}$ already keeps the relative error below $1\%$ for any $N_B>0$ (while at a vacuum recurrence both occupations simply vanish). Giving these modes a genuine thermal meaning requires an extra link between $q_j$ and the mode energy, such as $q_j=e^{-(E_j-\mu)/T}$ \cite{Becattini:2017ljh,Becattini:2020qol}.

 \subsection{Non-inertial calibration and the explicit detuning correction}
 \label{subsec:ucl_unruh_limit}
 
In the Minkowski vacuum of a neutral scalar field, a right-Rindler mode carries $q_U=e^{-2\pi\omega/a}$ and mean occupation $N_U=q_U/(1-q_U)$ \cite{Unruh:1976db,Crispino:2007eb}. Choosing $r_j=\vert{}g_j\vert{}t_j=r_U(a,\omega_j)$ and $\eta_j=u_{B,j}/\vert{}g_j\vert{}$ for channel $j$, the calibrated occupation from Eq.~\eqref{eq:bosonic_number_calibrated} becomes
\begin{equation}
    \begin{split}
        N_{\eta_j}=
        \begin{cases}
        \sinh^2\bigl(\sqrt{1-\eta_j^2}\,r_j\bigr)/\bigl(1-\eta_j^2\bigr),&\eta_j^2<1,\\
        r_j^2,&\eta_j^2=1,\\
        \sin^2\bigl(\sqrt{\eta_j^2-1}\,r_j\bigr)/\bigl(\eta_j^2-1\bigr),&\eta_j^2>1.
        \end{cases},
    \end{split}
    \label{eq:ucl_detuned_mean}
\end{equation}
We keep $\eta_j$ bounded and expand $r_j=r_U=\sqrt{q_U}+q_U^{3/2}/3+O(q_U^{5/2})$ for this mode. All three branches give
\begin{equation}
    \begin{split}
        N_{\eta_j}
        =r_U^2+\frac{1-\eta_j^2}{3}r_U^4+O\bigl(r_U^6\bigr)
        =q_U+\biggl(1-\frac{\eta_j^2}{3}\biggr)q_U^2+O\bigl(q_U^3\bigr),
    \end{split}
    \label{eq:ucl_detuning_expansion}
\end{equation}
which matches the bosonic branch of Eq.~\eqref{eq:high_frequency_occupation}. Detuning enters the occupation number only at order $q_U^2$, whereas taking the logarithm shifts the modular gap already at order $q_U$, as shown in Eq.~\eqref{eq:high_frequency_modular_gap}. For any fixed $\omega>0$, the Boltzmann approximation gets sharper as $a\to 0$, though the occupation itself vanishes in that limit; at large $a/\omega$, the reference spectrum grows instead as $N_U\sim a/(2\pi\omega)$.
 
To check how well the Boltzmann approximation holds across a frequency band, we compare the weighted Bose integral $I_{\mathrm B}=\int_{\omega_{\min}}^\infty d\omega\,W(\omega)N_U(\omega)$ against its Boltzmann counterpart $I_{\mathrm{MB}}=\int_{\omega_{\min}}^\infty d\omega\,W(\omega)q_U(\omega)$, taking $W(\omega)\ge0$, $\omega_{\min}>0$, and $0<I_{\mathrm B}<\infty$. Using $N_U=q_U/(1-q_U)$, we have $N_U-q_U=N_Uq_U$, so the fractional error $(I_{\mathrm B}-I_{\mathrm{MB}})/I_{\mathrm B}$ reduces to the average of $q_U(\omega)$ under the normalized weight $W(\omega)N_U(\omega)/I_{\mathrm B}$. Because $q_U(\omega)=e^{-2\pi\omega/a}$ falls off monotonically with $\omega$, it is bounded above by its value at the infrared edge, yielding $0\le (I_{\mathrm B}-I_{\mathrm{MB}})/I_{\mathrm B}\le e^{-2\pi\omega_{\min}/a}$. Given any relative tolerance $0<\delta<1$, it is therefore sufficient to require $a\le2\pi\omega_{\min}/\ln(1/\delta)$—an observable-dependent condition rather than a critical acceleration. As a gapless test case, we set $W(\omega)=\omega^p$ and $\omega_{\min}=0$; for $p>0$, both integrals can be carried out in closed form,
\begin{equation}
    \begin{split}
        & I_p^{\mathrm B} =\int_0^\infty\frac{\omega^p\,d\omega}{e^{2\pi\omega/a}-1}
        =\Gamma\bigl(p+1\bigr)\zeta\bigl(p+1\bigr)\biggl(\frac{a}{2\pi}\biggr)^{p+1},
        \\ &
        ~~~I_p^{\mathrm{MB}}=\int_0^\infty\omega^p e^{-2\pi\omega/a}\,d\omega
        =\Gamma\bigl(p+1\bigr)\biggl(\frac{a}{2\pi}\biggr)^{p+1},
    \end{split}
    \label{eq:ucl_gapless}
\end{equation}
where $\zeta$ is the Riemann zeta function. For $p>0$, both moments scale as $a^{p+1}$, so they—along with their absolute difference—vanish as $a\to 0$. Yet their ratio stays fixed at $\zeta(p+1)$, leaving an acceleration-independent Maxwell--Boltzmann relative error, $\frac{I_p^{B}-I_p^{\mathrm{MB}}}{I_p^{B}}=1-\frac{1}{\zeta(p+1)}$. This happens because a gapless integral always picks up soft modes around $\omega\sim T_U=a/(2\pi)$, where the Bose correction remains sizable. Pointwise dilution at fixed positive frequency therefore does not carry over to the full integrated spectrum; restoring a uniform bound on the relative error requires a fixed positive infrared cutoff.

\subsection{The Poisson limit and the Heisenberg--Weyl algebra}
 \label{The Poisson limit and the HW algebra}
 
Consider the total pair number $n$ across $m$ independent bosonic channels, each following a geometric distribution with mean $N_j$. Its probability generating function is $G_m(z)=\prod_{j=1}^m[1+N_j(1-z)]^{-1}$, whose logarithmic derivatives at $z=1$ yield the factorial cumulants $\kappa_\ell^{(F)}=(\ell-1)!\sum_jN_j^\ell$. Defining $\Lambda_m=\sum_jN_j$ and $A_{2,m}=\sum_j N_j^2$, and applying the bound $0\le x-\ln(1+x)\le x^2/2$ ($x\ge 0$) for $0\le z\le 1$, we obtain $0\le\ln G_m(z)+\Lambda_m(1-z)\le\tfrac12(1-z)^2 A_{2,m}$. Whenever $\Lambda_m\to\Lambda>0$ and $A_{2,m}\to 0$, it follows that $G_m(z)\to e^{\Lambda(z-1)}$, so the total count converges to a Poisson distribution \cite{Tsang:2021ngd}—even if the individual channel occupations are unequal.

Describing the collective dynamics requires stronger assumptions: at each $m$, we assign identical time-independent pair Hamiltonians to all channels, start from a product vacuum, and adopt a common phase convention so that every channel shares the same ratio $\widetilde\beta_{B,m}/\widetilde\alpha_{B,m}^*=\sqrt{q_m}\,e^{i\varphi_m}$. The total pair number then follows a negative-binomial distribution, $P_m(n)=D_m(n)(1-q_m)^m q_m^n$ \cite{Gasperini:1990hz,Fu:1996ne}, where $D_m(n)=\binom{m+n-1}{n}=(m)_n/n!$ gives the number of ways to place $n$ pairs into $m$ channels and $(m)_n$ denotes the rising factorial. Introducing the collective generators $K_+=\sum_{j=1}^m b_{Rj}^\dagger b_{Lj}^\dagger$, $K_-=K_+^\dagger$, and $K_0=\tfrac12\sum_j(n_{Rj}+n_{Lj}+1)$, which satisfy $[K_-,K_+]=2K_0$ and $[K_0,K_\pm]=\pm K_\pm$, the product vacuum carries lowest weight $m/2$, and the normalized collective states take the form
\begin{equation}
    \begin{split}
        |n;m\rangle
        =\frac{\bigl(K_+\bigr)^n}{\sqrt{n!\bigl(m\bigr)_n}}|0\rangle_{\mathrm{pair}}
        =\frac{1}{\sqrt{D_m\bigl(n\bigr)}}
        \sum_{n_1+\cdots+n_m=n}|\mathbf n\rangle_R|\mathbf n\rangle_L,
    \end{split}
    \label{eq:ucl_collective_basis}
\end{equation}
where $\mathbf n=(n_1,\ldots,n_m)$ collects the occupation numbers in each wedge. Because every configuration with a given $n$ shares the same amplitude and phase, collecting terms in the product state by total pair number yields
\begin{equation}
    \begin{split}
        |\Omega_m\rangle
        =\sum_{n=0}^{\infty}
        \sqrt{D_m\bigl(n\bigr)\bigl(1-q_m\bigr)^m q_m^n}\,
        e^{in\varphi_m}|n;m\rangle,
    \end{split}
    \label{eq:ucl_collective_wavefunction}
\end{equation}
with squared amplitudes given by $P_m(n)$. Since all generators are identical, the Lanczos coefficients evaluate to $a_n^{(m)}=2u_{B,m}(n+m/2)$ and $b_{n+1}^{(m)}=\vert{}g_{B,m}\vert{}\sqrt{(n+1)(m+n)}$, meaning that the states $\vert{}n;m\rangle$ coincide with the vacuum Lanczos basis up to phase factors.

\begin{figure}[tbp]
 	\centering
 	\includegraphics[width=\linewidth]{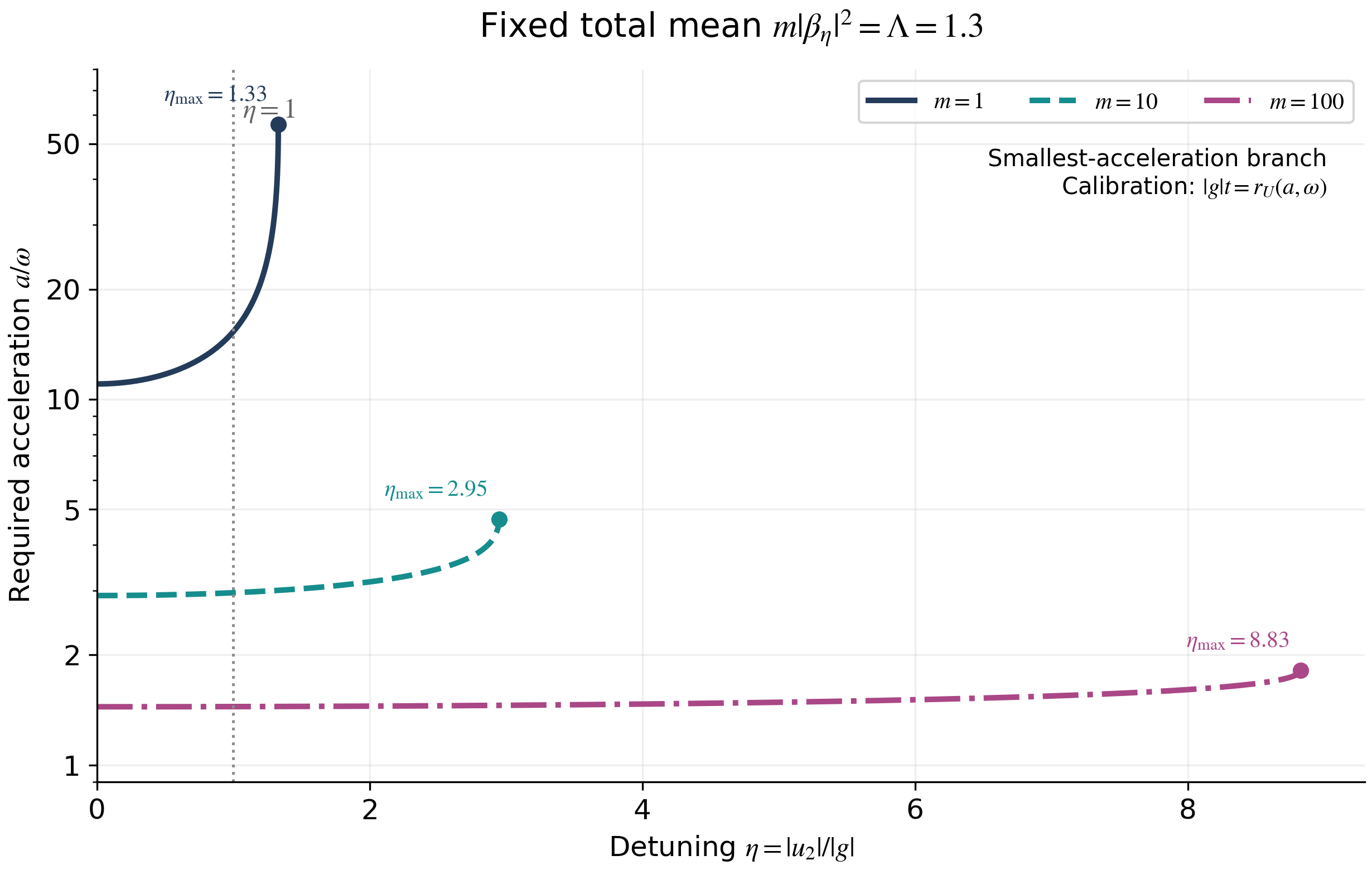}
 	\caption{Required acceleration $a/\omega$ versus detuning $\eta=\vert{}u_B\vert{}/\vert{}g_B\vert{}$. We fix the total mean occupation at $m\vert{}\beta_\eta\vert{}^2=\Lambda=1.3$. The curves show $m=1$, $10$, and $100$ independent pair channels. We use the calibration $\vert{}g\vert{}t=r_U(a,\omega)$. For $\eta>1$, we plot the lowest-acceleration branch. Required acceleration grows with detuning. Each curve stops at $\eta_{\max}=\sqrt{1+m/\Lambda}$. Above this value, the target occupation is unreachable. The vertical axis is on a log scale.}
 	\label{fig:unruh_calibrated_fermion1}
 \end{figure}

Defining the rescaled operators $A_m=K_-/\sqrt{m}$ and $A_m^\dagger=K_+/\sqrt{m}$, we find $[A_m,A_m^\dagger]=1+2\hat n/m$ and $A_m^\dagger\vert{}n;m\rangle=\sqrt{(n+1)(1+n/m)}\,\vert{}n+1;m\rangle$ on the collective ladder, so that at any fixed $n$ the matrix elements reduce to those of a harmonic oscillator as $m\to\infty$. Holding the total mean occupation fixed at $m q_m/(1-q_m)=\Lambda$ yields $q_m=\Lambda/(m+\Lambda)$ and $\vert{}\widetilde\beta_{B,m}\vert{}^2=\Lambda/m$, driving the pair-number distribution toward the Poisson law $e^{-\Lambda}\Lambda^n/n!$. Assuming further that the phase converges as $e^{i\varphi_m}\to e^{i\varphi}$, the isometry $\vert{}n;m\rangle\mapsto \vert{}n\rangle_{\mathrm{eff}}$ maps Eq.~\eqref{eq:ucl_collective_wavefunction} to
\begin{equation}
    \begin{split}
        |\gamma\rangle_{\mathrm{eff}}
        =e^{-|\gamma|^2/2}\sum_{n=0}^\infty
        \frac{\gamma^n}{\sqrt{n!}}|n\rangle_{\mathrm{eff}},
        \qquad
        \gamma=\lim_{m\to\infty}\sqrt m\,
        \frac{\widetilde\beta_{B,m}}{\widetilde\alpha_{B,m}^*},
    \end{split}
    \label{eq:ucl_hw_coherent_state}
\end{equation}
where $\gamma=\sqrt{\Lambda}\,e^{i\varphi}$, so that $\varphi$ sets the relative phases of the limiting coherent state. At zero detuning, matching $q_U=e^{-2\pi\omega/a_m}=\Lambda/(m+\Lambda)$ fixes the acceleration to $a_m=2\pi\omega/\ln(1+m/\Lambda)$, which vanishes as $m\to\infty$ for fixed $\omega$ and $\Lambda$. For nonzero detuning $\eta=\vert{}u_B\vert{}/\vert{}g_B\vert{}$, solving Eq.~\eqref{eq:ucl_detuned_mean} for the smallest $r_\eta=\vert{}g_B\vert{}t_B$ consistent with $N_B=\Lambda/m$ gives
\begin{equation}
    \begin{split}
        r_\eta=
        \begin{cases}
        \dfrac{\operatorname{arsinh}\sqrt{\bigl(1-\eta^2\bigr)\Lambda/m}}
        {\sqrt{1-\eta^2}},
        &0\leq\eta<1,\\[7pt]
        \sqrt{\Lambda/m},&\eta=1,\\[7pt]
        \dfrac{\arcsin\sqrt{\bigl(\eta^2-1\bigr)\Lambda/m}}
        {\sqrt{\eta^2-1}},
        &1<\eta\leq\eta_{\max}.
        \end{cases},
    \end{split}
    \label{eq:the relation reta}
\end{equation}
with $\eta_{\max}=\sqrt{1+m/\Lambda}$. Because the oscillatory branch is bounded by $N_B\le 1/(\eta^2-1)$, detunings beyond $\eta_{\max}$ cannot achieve the target occupation, while the principal inverse sine picks out the earliest solution. Substituting into $\tanh r_\eta=e^{-\pi\omega/a_\eta}$ yields $a_\eta/\omega=-\pi/\ln(\tanh r_\eta)$, which we plot for $\Lambda=1.3$ in Fig.~\ref{fig:unruh_calibrated_fermion1}. At fixed $m$, stronger detuning demands a larger acceleration, and each curve crosses $\eta=1$ smoothly before terminating at $\eta_{\max}$; increasing the number of channels reduces the required acceleration, since every channel carries only a mean occupation of $\Lambda/m$.
 
\subsection{Collective geometry and right--left entanglement}
 \label{subsec:state_geometry_krylov}
\begin{figure}[tbp]
    \centering
    \includegraphics[width=0.93\linewidth]{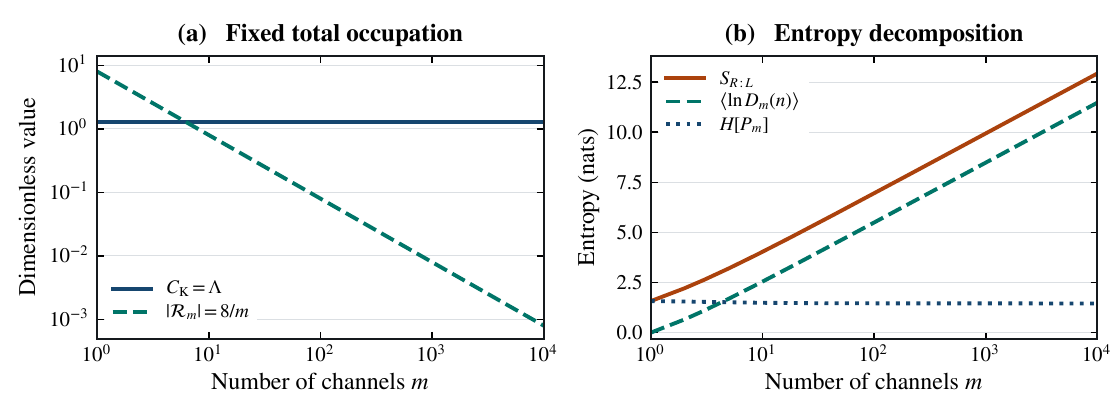}
    \caption{Identical bosonic channels at fixed $\Lambda=1.3$.
    (a) Collective Krylov complexity and magnitude of the Ricci scalar.
    (b) The right--left entropy is the sum of the total-count entropy $H[P_m]$
    and the mean configuration entropy $\langle\ln D_m(n)\rangle$.}
    \label{fig:collective_entropy}
\end{figure}

Now we vary the shared occupation and phase across all $m$ channels, setting $q=q_m=\Lambda/(m+\Lambda)$ and $\varphi=\varphi_m$. Because the state is a product, the individual Fubini--Study metrics simply add up, and Eq.~\eqref{eq:fs_general_pullback} yields
\begin{equation}
    \begin{split}
        ds_m^2=\frac{m\,dq^2}{4q\bigl(1-q\bigr)^2} + \frac{mq}{\bigl(1-q\bigr)^2}d\varphi^2
    = \frac{d\Lambda^2}{4\Lambda\bigl(1+\Lambda/m\bigr)}+
        \Lambda\biggl(1+\frac{\Lambda}{m}\biggr)d\varphi^2.
    \end{split}
    \label{eq:physical_collective_FS_metric}
\end{equation}
This metric has Ricci scalar $\mathcal R_m=-8/m$. With $\rho=\sqrt{\Lambda}$ at fixed $\Lambda$, it approaches the flat plane $d\rho^2+\rho^2d\varphi^2$ as $m\to\infty$. For every $m$, the area element remains $\tfrac12\,d\Lambda\,d\varphi$, and the mean Lanczos index is $C_K=\sum_n nP_m(n)=\Lambda$; integrating from the vacuum to $\Lambda$ over a full phase period then gives $V_m=\pi\Lambda=\pi C_K$ \cite{Zhai:2024tkz}. While mapping to a single effective oscillator keeps the collective amplitudes intact, it loses track of the bipartition between right and left modes. To compute the right--left entanglement, we go back to Eqs.~\eqref{eq:ucl_collective_basis} and~\eqref{eq:ucl_collective_wavefunction}. At each fixed $n$, all $D_m(n)$ configurations share equal Schmidt weights, so tracing out the left modes leaves $D_m(n)$ eigenvalues of $\rho_R$, each equal to $P_m(n)/D_m(n)$. The entanglement entropy therefore splits into two pieces: $S_{R:L}=-\operatorname{Tr}(\rho_R\ln\rho_R)=H[P_m]+\sum_{n=0}^{\infty}P_m(n)\ln D_m(n)$. Here $H[P_m]=-\sum_n P_m(n)\ln P_m(n)$ measures the uncertainty in the total pair count, while the second term captures how uncertain the channel layout remains once $n$ is fixed (for $n=1$, a single pair can sit in any of the $m$ channels, contributing $\ln m$). Alternatively, since the channels are independent and each right mode obeys a geometric law with mean $\Lambda/m$, we can simply add their entropies to get
\begin{equation}
    \begin{split}
        S_{R:L}
        =m\biggl[
        \biggl(1+\frac{\Lambda}{m}\biggr)
        \ln\biggl(1+\frac{\Lambda}{m}\biggr)
        -\frac{\Lambda}{m}\ln\frac{\Lambda}{m}
        \biggr].
    \end{split}
\end{equation}
At fixed $\Lambda>0$, expanding this expression yields $S_{R:L}=\Lambda\ln m+\Lambda(1-\ln\Lambda)+\Lambda^2/(2m)+O(m^{-2})$. Meanwhile, the total-count entropy approaches its Poisson limit: for any fixed $1<r<1+1/\Lambda$, we have $G_m(r)=[1-\Lambda(r-1)/m]^{-m}\le[1-\Lambda(r-1)]^{-1}$, so $P_m(n)\le G_m(r)r^{-n}$ provides a uniform exponential tail that justifies passing the limit inside the entropy sum. As shown in Fig.~\ref{fig:collective_entropy}(a), the curvature drops to zero while $C_K$ stays fixed at $1.3$. In panel~(b), the total-count entropy settles near $1.456$ nats, whereas $S_{R:L}$ climbs from $1.575$ to $12.932$ nats as $m$ goes from $1$ to $10^4$, showing that only the configuration term grows logarithmically.

\section{Conclusions and outlook}
\label{sec:conclusions}

In this work, we investigated how particle production relates to Krylov complexity in non-inertial systems. Starting from the $SU(1,1)$ and $SU(2)$ pair Hamiltonians, we derived the bosonic and fermionic Bogoliubov coefficients and stated when they agree with the field-mode description. For a single pair evolving from the vacuum under a constant Hamiltonian, the Krylov complexity matches the mean occupation, $C_{K,\sigma}=\vert{}\widetilde{\beta}_\sigma\vert{}^2$. In the bosonic case, we recover exponential growth, quadratic growth, and bounded oscillations \cite{Ma:2026ksc}. In the fermionic case, the complexity never exceeds unity; under unrestricted evolution, the occupation can cross $1/2$ and turn the signed modular gap negative. Once we calibrate the model to the Unruh spectrum at zero detuning, adding nonzero detuning lowers the occupation at every positive frequency. As a result, the spectral temperature stays at or below the Unruh temperature, and fermionic population inversion cannot occur.

Next, we examined the Fubini--Study geometry of the pair states, which is hyperbolic for bosons and spherical for fermions. In either case, integrating from the vacuum to a fixed occupation over a full phase period gives an area of $\pi C_K$. For two independent pairs with equal couplings, we compared detunings $(u,u)$ and $(u,-u)$: both produce the same right-mode density matrix at all times, yet their global Krylov complexities can disagree, with a lower bound set by the overlap of the opposite-detuning single-pair states. For two fermionic pairs, this gap is exact and equals the probability of the antisymmetric one-pair state, which contains just one pair but first enters at Lanczos index two. At $u=g$ and $\Omega_F t=\pi/2$, both evolutions give $\rho_R=I_4/4$, while $C_{++}=1$ and $C_{+-}=3/2$ (Fig.~\ref{fig:two_fermionic_pairs}). Finally, for $m$ identical bosonic channels with fixed total mean $\Lambda>0$, increasing $m$ drives the pair count to a Poisson distribution, contracts the collective algebra to the Heisenberg--Weyl algebra, and flattens the state geometry. Here $C_K$ remains fixed at $\Lambda$, whereas the right--left entanglement entropy grows as $\Lambda\ln m$ because of the growing number of ways to distribute pairs across the channels (Fig.~\ref{fig:collective_entropy}).

Several open questions remain for future work. We intend to compute the Bogoliubov coefficients for scalar and Dirac wave packets under nonuniform acceleration to check whether the chosen pair sector stays closed under full field evolution \cite{Bruschi:2010mc,Bruschi:2012uf,Friis:2013eva}. Another natural step is to compare our spectral temperature against the response of an Unruh--DeWitt detector following the same worldline \cite{Louko:2007mu,Barbado:2012fy}, and to use reduced-state geometry to bound the estimation precision of acceleration and detuning \cite{Banchi:2015rmr,Ercolessi:2012vwt}. On the complexity side, multiseed Krylov methods can clarify how unequal couplings or interactions alter the link between particle number and complexity \cite{Craps:2024suj}. It would also be interesting to test whether two detectors can tell apart states with identical local spectra using the correlations they harvest \cite{Li:2025bzd,Liu:2025bpp}.

 \section*{Acknowledgements}
We thank Wentao Liu and Ming-Qi Ma for helpful discussions at the early stage of this work, and Hai-Qing Zhang for useful discussions. LHL is supported by the NSFC (Grant No.~12665009) and the Hunan Provincial Department of Education (Grant No.~25B0480). TL is supported by the NSFC (Grant No.~12665017) and the Natural Science Foundation of Guizhou Minzu University (Grant No.~GZMUBS7).

\end{document}